\documentclass{article}
\usepackage{fullpage}
\usepackage{graphicx} % Required for inserting images
\usepackage[comma, authoryear]{natbib}

\usepackage{graphicx}
\usepackage[textwidth=8em,textsize=small]{todonotes}
\usepackage{amsmath}
\usepackage{amssymb}
\usepackage{amsthm}
\usepackage{amsfonts}
\usepackage{url}
\usepackage{hyperref}
\usepackage{cleveref}
\usepackage{nicefrac}       % compact symbols for 1/2, etc.
\usepackage{microtype}      % microtypography
\usepackage{lipsum}
\usepackage{graphicx}
\usepackage[shortlabels]{enumitem}
\usepackage{mathtools}
\usepackage{stmaryrd} %for bag notation
\usepackage{nicefrac}
\usepackage{pifont}% http://ctan.org/pkg/pifont
\usepackage{natbib}
\usepackage{enumitem} % For customizing the enumerate environment
\usepackage{sidecap}
\usepackage{longtable}
\usepackage{booktabs}
\usepackage{multirow}
\usepackage{authblk}

\newcommand{\bs}[1]{\boldsymbol{#1}}

\newtheorem{proposition}{Proposition}
\newtheorem{definition}{Definition}
\newtheorem{theorem}{Theorem}
\newtheorem*{theorem*}{Theorem}
\newtheorem*{lemma*}{Lemma}

\newcommand\blinded[1]{\emph{blinded for review}}

\newcommand{\detector}{\ensuremath{\boldsymbol{D}}}
\newcommand{\detectork}{\ensuremath{D_k}}

\theoremstyle{remark}

\theoremstyle{definition}

\title{\textbf{Model-assisted betting for multistream sequential change-point detection and localization}}
\author[1,4]{Jacob Spertus}
\author[2]{Bruno Rémillard}
\author[3]{Yunhong Lyu}
\author[4]{Bouchra Nasri}
\affil[1]{Department of Statistics, University of California, Berkeley, USA}
\affil[2]{HEC Montréal, Montréal, Canada}
\affil[3]{Department of Mathematics and Statistics, Trent University, Peterborough, Canada}
\affil[4]{École de Santé Publique, Université de Montréal, Montréal, Canada}
\date{\today}

\begin{document}

\maketitle

\begin{abstract}
    \noindent
    We develop a model-assisted strategy to shorten detection delays in multistream sequential change-point detection with test supermartingales. 
    The key device is a \textit{spending process}, which is a user-defined probability distribution over streams. 
    A spending process can shift in response to past data, placing more weight on streams considered likely to change soon.
    We show that the resulting detectors control the global average run length or probability of false alarm across streams without relying on the correctness of the underlying model for the spending process. 
    However, an accurate model reduces the aggregated delay between true changes and alarms compared to a uniform Bonferroni adjustment.
    We propose using an edge-weighted \emph{proximity graph} to design an effective spending allowance for structured data streams. 
    As a bonus, graphs can encode dependency information that supports efficient joint detection by multiplying or averaging statistics across streams according to the dependency structure. 
    We demonstrate the utility of these algorithms in numerical simulations and in a public health application: monitoring viral concentrations for changes across a network of water treatment sites. 
\end{abstract}

\section{Introduction}

In sequential multistream change-point detection, a sequence of $K$ data streams $(\bs{X}_t)_{t \in \mathbb{N}}$ is continuously observed, and can shift from a \emph{pre-change distribution}
$P \in \mathcal{P}$ to a post-change distribution $Q \in \mathcal{Q}$ at \emph{first change-point} $\nu_0 \in \mathbb{N} \cup \infty$. 
In this paper, $\mathcal{P}$ and $\mathcal{Q}$ can represent arbitrary complexities, including within-stream and cross-stream dependencies and nonparametric models.\footnote{
If $\mathcal{P}$ contains a single (joint) distribution, the pre-change model is \textit{simple}; otherwise it is \textit{composite}.
If $\mathcal{P}$ is indexed by a finite-dimensional parameter vector, the pre-change model is composite and \textit{parametric};
if $\mathcal{P}$ cannot be indexed by a finite-dimensional parameter, it is \textit{nonparametric}.
The same goes for $\mathcal{Q}$.}
The pre-change distribution induces a marginal distribution $P_k$ on each stream, so that $(X_{tk})_{t=1}^{\nu_k} \sim P_k$ and $(X_{tk})_{t=\nu_k+1}^{\infty} \sim Q_k$.
The vector of change-points $\bs{\nu} := [\nu_1,\ldots,\nu_K]$ is called the \emph{configuration}, so that $\nu_0 = \min_k \nu_k$. 
The \emph{global null} is the particular configuration $\bs{\nu} = [\infty, \ldots, \infty]$, where the data streams never depart from the pre-change model. 
The set of always \emph{null streams} is denoted $\mathcal{N}(\bs{\nu}) := \{k \in [K] : \nu_k = \infty\}$, so that under the global null $\mathcal{N}(\bs{\nu}) = \{1, \ldots, K\}$.
The tuple $(P, \bs{\nu}, Q)$ describes a complete change-point model specifying the data-generating distribution of $(\bs{X}_t)$.
We write $\mathbb{P}_{P, \bs{\nu}, Q}$ and $\mathbb{E}_{P, \bs{\nu}, Q}$ for probability and expectation under this distribution, and $\mathbb{P}_{P, \infty}$ and $\mathbb{E}_{P, \infty}$ as their shorthand under the global null.

A \emph{joint detector} $D \in \mathbb{N}$ is a single stopping time that attempts to rapidly identify $\nu_0$, the time at which $(\bs{X}_t)$ has moved from $\mathcal{P}$ to $\mathcal{Q}$. 
A \textit{localized detector} $\detector = [D_1,\ldots,D_K] \in \mathbb{N}^K$ is a vector of $K$ stopping times, one for each marginal stream.
$D_k$ attempts to identify when stream $k$ has moved from $\mathcal{P}_k$ to $\mathcal{Q}_k$.
As we will see, a joint detector is equivalent to a localized detector on a single stream that pools information across the original $K$ streams.
Both joint and localized detectors should ideally 
(i) not occur too frequently before their target change-points and 
(ii) typically have a short delay after their target change-points. 
In particular, we require that the \emph{average run length} (ARL) or \emph{probability of false alarm} (PFA), defined formally as
$$\mbox{ARL}(\detector) := \sup_{P \in \mathcal{P}} \mathbb{E}_{P, \infty}[\min_k \detectork] \quad \mbox{and}\quad \mbox{PFA}(\detector) := \sup_{P \in \mathcal{P}} \mathbb{P}_{P, \infty} \left(\min_k \detectork < \infty \right),$$
is bounded by a user-defined \emph{level} $\alpha \in (0,1)$ for any true pre-change distribution $P \in \mathcal{P}$.
The ARL measures the expected number of observations before a false alarm in any stream under the global null.
The PFA measures the probability of falsely detecting any change in any stream ever when the global null is true. 
A detector that controls an appropriate measure of false alarms is called \emph{valid}.
In particular,  $\detector$ is \emph{ARL-valid} if $\mbox{\emph{ARL}}(\detector) \geq 1/\alpha$ and \emph{PFA-valid} if $\mbox{\emph{PFA}}(\detector) \leq \alpha$.

The central goal of this paper is to produce valid detectors that alarm quickly after true changes. 
There are various ways to formalize this.
A \emph{consistent} detector is one that eventually declares every real change, satisfying
$$
\mathbb{P}_{P, \bs{\nu}, Q}(\detectork < \infty) = 1 \quad \text{for all } k \notin \mathcal{N}(\bs{\nu}),~ P \in \mathcal{P},~ Q \in \mathcal{Q}.
$$
Consistency is a minimally necessary, but insufficient, criterion for a detector to be useful, since a consistent detector may take an arbitrarily long time to declare a change.
\textit{Efficiency} requires that each detector stop quickly after its change-point, on average.\footnote{
There are various ways to define an efficiency criterion.
Here we define the CAD as a function of $\bs{\nu}$, but it is often removed by taking a supremum over configurations \citep{pollack1975}.
Our choice is deliberate, since any efficiency benefit of model-adaptive spending (\Cref{sec:adaptive_spending}) depends on the approximate correctness of that model, which a worst-case configuration obscures.
\citet{lorden1971procedures}'s \textit{worst average delay} takes the largest expected delay over configurations \emph{and} sample histories of non-zero measure; it is more pessimistic.
Besides the expected delay, other functionals of the delay distribution---such as percentiles of the delay or the cumulative number of true detections at a fixed delay---could also be targeted.
}
For a fixed configuration $\bs{\nu}$, the \textit{total conditional average delay} for stream $k$ is
The \emph{total conditional average delay} is
    $$\mbox{CAD}(\detector; \bs{\nu})
      := \sum_{k \notin \mathcal{N}(\bs{\nu})} \mathbb{E}_{P, \bs{\nu}, Q}\!\left[(\detectork - \nu_k) \mid \detectork \geq \nu_k\right],
  \qquad k \notin \mathcal{N}(\bs{\nu}).$$
It is the sum over non-null streams of the expected delay, averaged over sample paths on which each detector fires after its change-point (there is no credit for false alarms).
Among valid detectors, one is more \emph{total-CAD-efficient} than another for configuration $\bs{\nu}$ if its total conditional average delay is smaller.

We describe approaches to constructing approximately efficient detectors by pushing test supermartingales (TSMs) through the Shiryaev-Roberts procedure.
Joint detectors aggregate TSMs via combining functions; localized detectors use an auxiliary, time-adaptive, user-defined probability model called a \emph{spending process} to allocate attention to streams that are likely to change soon. 
\Cref{thm:globally_valid_detectors} is our main result, and shows that we can control the ARL or PFA of a multistream detector under any predictable spending process.
\Cref{thm:consistency} shows that PFA-controlled localized detectors are \emph{consistent}---they eventually declare a true change---when the constituent test supermartingales produce \emph{tests of power one}, diverging to $\infty$ under any true alternative $Q \in \mathcal{Q}$ \citep{robbinsSiegmund74}. 
We describe how to construct spending processes using graphical models, but any model could be used to specify the process.
We emphasize that the model may improve efficiency, but its accuracy does not affect the validity of the resulting algorithms.

\begin{figure}[t]
    \centering
    \includegraphics[width=0.7\linewidth]{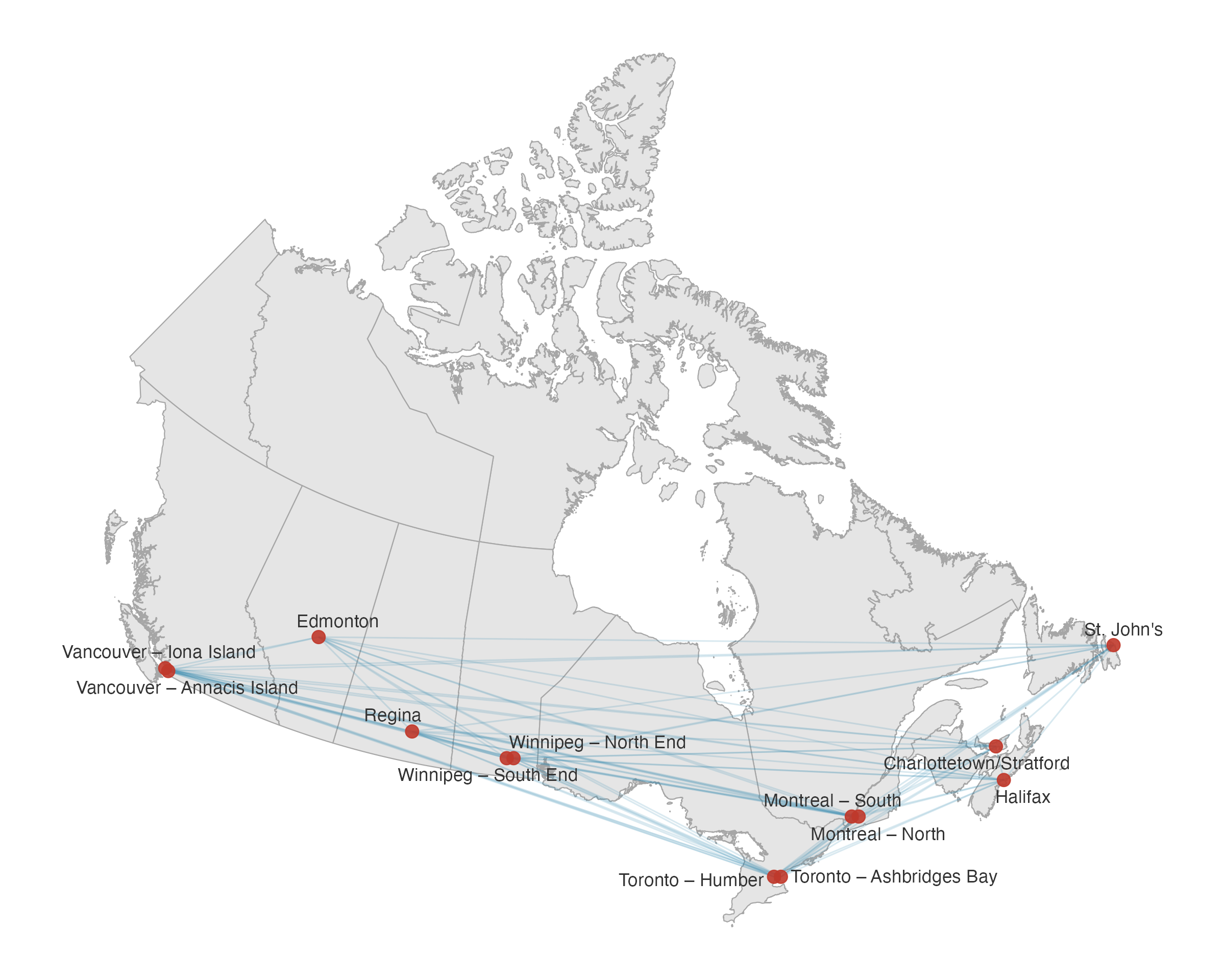}
    \caption{A fully connected proximity graph on the $K = 13$ Canadian NWMP sites meeting the inclusion criteria described below. Edge weight is the great-circle distance (km) between sites; darker and thicker edges are shorter (closer) and more informative for a graph-aware allowance, while long coast-to-coast edges are drawn very faint. Site coordinates are city centroids, so same-city facility pairs (Toronto, Montreal, Winnipeg, and the two Vancouver-area sites) are jittered apart for display.}
    \label{fig:wastewater-proximity}
\end{figure}

Our graphical spending process is motivated by the problem of detecting epidemics when measuring weekly viral concentrations at wastewater treatment sites.
\Cref{fig:wastewater-proximity} displays a proximity graph for the geographic distance between 13 monitoring sites sampled as part of the Canadian National Wastewater Monitoring of Pathogens (NWMP) project. 
Fast detection of deviations from an endemic baseline allows lead time for public health officials to make key decisions, while limiting false alarms is necessary to avoid squandering resources and undermining public trust in the surveillance system.
Monitoring sites represent nodes on an edge-weighted graph, where the weights correspond to viral transmission rates---possibly proxied by shared municipalities, geographic distances, population flows, or transit times.
Such features may predict the spread of epidemics in space and time, and a detection algorithm could leverage them to focus attention on nodes near recently declared changes, thereby shortening delay times.

In \Cref{sec:background} we provide a brief overview of the literature on change-point detection to situate our work.
\Cref{sec:tsms_and_detectors} reviews constructing detectors from TSMs in the univariate case. 
\Cref{sec:localization} then describes spending processes, proves that they control the ARL or PFA, and proves that PFA-controlled detectors are consistent when the underlying TSMs are tests of power one.
\Cref{sec:marginal_models} describes some important models---simple Gaussian AR($p$) and composite $[0,1]$-bounded marginals---and tests of power one under those models.
\Cref{sec:graphs} introduces graphs as a flexible device to construct spending processes for structured data streams. 
\Cref{sec:simulations} evaluates delay times for joint and localized detectors under simulated data streams. 
\Cref{sec:wastewater} applies graph-assisted detection to the NWMP wastewater data.
We discuss our results, extensions to other error metrics, and directions for future work in \Cref{sec:discussion}.
Our algorithms, simulations, and case-study are available in an R software package available at \url{https://github.com/spertus/multivariate-change-point-detection}.

\section{Background}
\label{sec:background}

Change-point algorithms are well studied and widely used. 
They originated\footnote{
For a history of change-point detection from a theoretical perspective see \citet[\S 4]{lai2001sequential}.
For a review of developments in the multivariate problem, see \citet{epprecht2015statistical}.
} in control charts for monitoring industrial processes \citep{shewart1931}, 
and advanced significantly after Wald's foundational work in sequential analysis with the development of the CUSUM and Shiryaev-Roberts (S-R procedures) \citep{wald45, page1954, shiryaev_1963, roberts_1966}.
Both those techniques are based on modifying Wald's expected-stopping-time-optimal sequential probability ratio test (SPRT):
the CUSUM procedure starts a new SPRT at each time and takes the largest, while the S-R procedure starts a new SPRT at each time and sums them.
In the case of IID data, these procedures satisfy a number of optimality conditions in terms of functionals of the detection delay distribution \citep{lorden1971procedures, pollack1975, pollack_1985, lai2001sequential}.
Change-point detection is also known as anomaly detection \citep{scharwachter2020statistical}, and continues to expand into new applications in controlling clinical prediction algorithms \citep{fengEtal2022} and monitoring biomarkers \citep{kishore2026}, among many other use cases.

The fundamental tools we use are based on generalizations of the SPRT, called \textit{test supermartingales} (TSMs)---sequential test statistics that guarantee time-uniform error control \citep{ramdasEtal23}.
A TSM can be interpreted as the amount of wealth accrued by a gambler over time if they start with one unit of currency and make repeated bets against the null hypothesis.
If the null is true, the bets are unfavourable, and the amount of money the gambler can ever make is upper bounded in probability \citep{ville39}.
Indeed, $E$-\textit{detectors} are change-point algorithms that control error by passing TSMs\footnote{More generally, they employ $E$-\textit{processes}, which are upper bounded by TSMs.} through the S-R or CUSUM procedure \citep{shin_2023}.
For instance, \citet{vovk2021} used TSMs constructed from conformal $P$-values to test for deviations from exchangeability.
\citet{shin_2023} constructed mixture betting TSMs to detect mean shift in bounded sequences, a that technique attains the optimal conditional average delay asymptotically in the ARL-level $\alpha$ \citet{ram2026asymptotically}.
Recently, \citet{dandapanthula25} proposed a new error metric for multivariate monitoring called the \textit{error over patience} (EOP), which circumnavigates the fundamental impossibility of admitting a finite ARL while controlling Type I error.
In \Cref{app:eop_control} of our appendix, we show that our algorithms control the EOP if change declarations are allowed to revert.

\section{Univariate detectors from test supermartingales}
\label{sec:tsms_and_detectors}

Detectors may be constructed by passing generic TSMs through the Shiryaev-Roberts procedure. 
We review the univariate case here, temporarily dropping notation for the streams $1,\ldots,K$. 
In what follows, we will make use of \textit{filtrations} $\mathcal{F} := (\mathcal{F}_t)$, where $\mathcal{F}_t$ is a sigma-field representing all the information available at time $t$.
The nesting condition $\mathcal{F}_0 \subseteq \mathcal{F}_1 \subseteq \ldots$ ensures that information is never forgotten.  
We generally let $\mathcal{F}_t := \sigma(\bs{X}_1, \ldots, \bs{X}_t)$ be the sigma-field generated by the already-observed data.
Where necessary, $\mathcal{F}_{tk} := \sigma(X_{1k}, \ldots, X_{tk})$ is generated by the $k$th marginal sequence $(X_{tk})$ only. 
A generic process $(Y_t)$ is $\mathcal{F}$-\emph{predictable} if $Y_{t}$ depends only on $\mathcal{F}_{t-1}$.

\begin{definition}[Supermartingales]
    A \emph{non-negative supermartingale} (NNSM) under $P$, adapted to filtration $\mathcal{F}$, is a discrete-time stochastic process $(M_t)_{t \in \mathbb{N}}$ such that $M_t \geq 0$,
    $\mathbb{E}_P[M_t] < \infty$, and
    $$\mathbb{E}_P[M_t | \mathcal{F}_{t-1}] \leq M_{t-1}.$$
    If additionally $M_0 = 1$, $(M_t)$ is an NNSM starting at 1.
    A \emph{test supermartingale} (TSM) for $\mathcal{P}$ is a sequence $(M_t)$ that is an NNSM starting at 1 for every $P \in \mathcal{P}$.
\end{definition}

\noindent Martingales model sequential betting games with unfavourable odds: a hypothetical Gambler can only expect to lose money on each round, and $M_t$ is their total wealth after $t$ rounds \citep{shafer_vovk_2019, ramdasEtal23}.
The Gambler's wealth at any time is bounded above by Ville's inequality \citep{ville39}, such that the probability it ever exceeds $1/\alpha$ is less than $\alpha$, for any $\alpha \in (0,1)$.
Canonically, likelihood ratios are TSMs for a simple-vs-simple tests, forming the basis for Wald's SPRT \citep{wald45, robbins1970statistical}.

Detectors can be constructed from sums of TSMs.
For any $i \in \mathbb{N}$, let $\Lambda^{(i)}_t$ be a non-negative \emph{increment} satisfying $\mathbb{E}_P\!\left[\Lambda^{(i)}_t \mid \mathcal{F}_{t-1}\right] \leq 1$ for every $P \in \mathcal{P}$, with the convention that an empty product equals 1 and $i \in \mathcal{N}$. 
A \emph{delayed TSM} started at time $i$ is
$$M^{(i)}_t := \prod_{j=i}^{t} \Lambda^{(i)}_j.$$
It is equal to 1 before time $i$ and accrues the increments $\left(\Lambda^{(i)}_j\right)$ thereafter; each $\left(M^{(i)}_t \right)_{t \geq i-1}$ is itself a TSM for $\mathcal{P}$.
When every delayed TSM does use a common increment sequence, $\Lambda^{(i)}_t = \Lambda_t$ for all $i \leq t$, we drop the superscript.
The \emph{Shiryaev-Roberts (S-R) statistic} is the sum of the delayed TSMs,
$R_t := \sum_{i=1}^{t} M_t^{(i)}.$
If every delayed TSM uses the same increments, then $\Lambda_t^{(i)} = \Lambda_t$ and we can write the S-R statistic recursively as $R_t = \Lambda_t \times (R_{t-1} + 1)$. 
Thresholding $(R_t)$ at $1/\alpha$ yields a detector whose ARL is at least $1/\alpha$: $D := \inf \{t \in \mathbb{N} : R_t > 1/\alpha\}$. 
We state and prove this in the more general multistream setting as \Cref{thm:globally_valid_detectors}.

% \begin{remark}[The S-R sum need not collapse]
% The familiar recursion $R_t = \Lambda_t \times (R_{t-1} + 1)$ is the special case in which all delayed TSMs share a common increment process, $\Lambda^{(i)}_t = \Lambda_t$ for every $i \leq t$, so that the sum collapses multiplicatively and $R_t$ can be maintained in constant time and memory. When the increments genuinely depend on the starting index---for example, when each TSM runs its own adaptive bets on the data accrued since time $i$---the sum does not collapse, and $R_t$ must be maintained by tracking the active TSMs individually at $O(t)$ cost per step. The results below are stated for the sum, so they cover both cases. Index-dependent bets are necessary to achieve efficient detection and computation under composite alternatives (\Cref{sec:Kcube-VARp}).
% \end{remark}

\section{Localized detectors via spending processes}
\label{sec:localization}

% Localization runs one detector per stream and spends a shared error budget across the streams.
% The resulting algorithm controls the global ARL or PFA under \emph{any} allocation of the budget over time.
% Any predictable rule for allocating the budget will do; \Cref{sec:graphs} develops proximity graphs as one powerful and flexible way to steer it, but validity does not rely on the accuracy of any such model.

We construct globally controlled sets of detectors through \emph{spending processes} that allocate an error budget over streams and time.
% The univariate primitive is a \emph{spending schedule}: a deterministic mapping $\pi : \mathbb{N} \rightarrow [0,1]^{\mathbb{N}}$ such that $\sum_{t \in \mathbb{N}} \pi_{t} = 1$; any probability mass function on $\mathbb{N}$ (e.g., a geometric distribution) is a spending schedule.
% The joint versions generalize this object across streams and allow it to be adaptive:
\begin{definition}[Joint spending processes]
    A \emph{joint spending schedule} $(\bs{\pi}_t)$ is an $\mathcal{F}$-predictable process, such that $\bs{\pi}_t := [\pi_{tk}]_{k=1}^K \in [0,1]^K$ and $\sum_{t=1}^{\infty} \sum_{k=1}^K  \pi_{tk} = 1$.
    A \emph{spending allowance} $(\bs{\gamma}_t)$ is an $\mathcal{F}$-predictable process such that $\sum_{k=1}^K \gamma_{tk} = 1$ for all $t \in \mathbb{N}$.
\end{definition}
\noindent
An allowance refreshes at every timestep with a budget of 1 unit across streams, while a spending schedule reflects a \emph{total} budget of 1 unit across streams and time.
A joint spending schedule can be thought of as a Bayesian prior on the configuration $\bs{\nu}$, although $\bs{\nu}$ is not random and the choice only affects efficiency and not validity. 
A schedule that concentrates around $\bs{\nu}$ will yield a more efficient PFA-valid detector than one that is diffuse (i.e., non-informative) or concentrated on the wrong value(s).
Either process can be used to construct adaptive detectors that control the global ARL or the global PFA, respectively:
\begin{theorem}[Globally valid detectors via spending processes]
\label{thm:globally_valid_detectors}
     For each stream $k \in [K]$ and each start index $i \in \mathbb{N}$, let $\left(M^{(i)}_{tk}\right)_{t \geq i-1}$ be a delayed TSM under each $P \in \mathcal{P}$ with respect to the global filtration $\mathcal{F}$, with increments $\Lambda^{(i)}_{tk} := M^{(i)}_{tk} / M^{(i)}_{(t-1)k}$ that may depend on the start index $i$.
     \begin{enumerate}
         \item Define any spending allowance $(\bs{\gamma}_t)$ and let $R_{tk}^\gamma := \sum_{i=1}^{t} \gamma_{ik} M^{(i)}_{tk}$, with $R_{0k}^\gamma := 0$.
         The detectors $
          \detectork^\gamma \;:=\; \inf\{t \in \mathbb{N} : R_{tk}^\gamma > 1/\alpha\}$ for $k \in [K],$
         are globally ARL-valid at level $\alpha$:
        $$
          \sup_{P \in \mathcal{P}} \mathbb{E}_{P, \infty}\!\bigl[\min_k \detectork^\gamma \bigr] \;\ge\; 1/\alpha.
        $$
        \item Define any joint spending schedule $(\bs{\pi}_t)$ and let $R_{tk}^\pi := \sum_{i=1}^{t} \pi_{ik} M^{(i)}_{tk}$, with $R_{0k}^\pi := 0$.
         The detectors $
          \detectork^\pi \;:=\; \inf\{t \in \mathbb{N} : R_{tk}^\pi > 1/\alpha\}$ for $k \in [K],$
         are globally PFA-valid at level $\alpha$:
        $$
          \sup_{P \in \mathcal{P}} \mathbb{P}_{P, \infty}\!\bigl(\min_k \detectork^\pi < \infty\bigr) \;\le\; \alpha.
        $$

     \end{enumerate}
\end{theorem}
\noindent The proof is given in \Cref{app:proof_globally_valid_detectors}.
We emphasize that for \Cref{thm:globally_valid_detectors} to hold, each marginal process $\left(M^{(i)}_{tk}\right)_{t \geq i-1}$ must be a delayed TSM with respect to the \emph{global} filtration $\mathcal{F}$, not just its marginal filtration $\mathcal{F}_k$; 
this restriction rules out some forms of cross-stream dependence.

When the delayed TSMs on a stream share a common increment sequence, $\Lambda^{(i)}_{tk} = \Lambda_{tk}$ for every $i \leq t$, the spending sums collapse to one-step recursions
$$R^\gamma_{tk} = \Lambda_{tk}\left(R^\gamma_{(t-1)k} + \gamma_{tk}\right), \qquad R^\pi_{tk} = \Lambda_{tk}\left(R^\pi_{(t-1)k} + \pi_{tk}\right),$$
which are the forms in which the statistics are usually presented and the cheapest to compute.
We write the sums throughout because the betting strategies we recommend (\Cref{app:betting-strategies}) for composite $\mathcal{Q}$ do not share common increments.

% \begin{remark}[$K = 1$ recovers the classical detectors]
% When $K = 1$, the allowance constraint forces $\gamma_{t1} = 1$ and Part 1 reduces to the S-R statistic $R_t = \sum_{i \leq t} M^{(i)}_t$ of \Cref{sec:tsms_and_detectors}, which under common increments is the recursion $R_t = \Lambda_t (R_{t-1} + 1)$: the classical S-R procedure of \Cref{sec:tsms_and_detectors} is the single-stream, unit-allowance case, and Part 1 specializes to the standard guarantee $\sup_{P \in \mathcal{P}} \mathbb{E}_{P, \infty}[D] \geq 1/\alpha$.
% Likewise, Part 2 with $K = 1$ recovers the scheduled S-R detector, whose PFA-validity follows from Ville's inequality applied to the convex mixture $R^\pi_t = \sum_{i \leq t} \pi_i M^{(i)}_t$ (\Cref{lem:delayed-representation}).
% \end{remark}

\noindent

The following proposition reveals that the familiar Bonferonni correction immediately produces globally valid detectors by applying \Cref{thm:globally_valid_detectors}.
\begin{proposition}[Bonferonni correction yields global ARL and PFA control]
    The Bonferonni correction, which adjusts the detectors threshold to $K/\alpha$, produces joint ARL or PFA controlled detectors.
\end{proposition}
\noindent This follows immediately from the fact that $\bs{\gamma}_t := [1/K]_{k=1}^K$ is a spending allowance and $\bs{\pi}_{t} = [\tilde{\pi}_{t} / K]_{k=1}^K$ is a joint spending schedule given any (univariate) spending schedule $\tilde{\pi}_{t}$.

\Cref{thm:globally_valid_detectors} controls false alarms under the global null, but says nothing about whether the resulting detectors are consistent.
In fact, consistency is automatic for (non-trivial) ARL-controlled detectors:
the constant process $\Lambda^{(i)}_{tk} \equiv 1$ is a TSM and $R^\gamma_{tk} = \sum_{i \leq t} \gamma_{ik}$ is certain to cross $1/\alpha$ eventually as long as $\gamma_{ik} >0$ for all $i \in \mathbb{N}$ and $k \in [K]$.
For PFA-controlled detectors, consistency is a real constraint on the underlying TSMs.
The following theorem, proved in \Cref{app:proof_consistency}, shows that a test of power one \citep{robbinsSiegmund74} is essentially all that is required: for every non-null stream $k \notin \mathcal{N}(\bs{\nu})$, the schedule must put positive mass on stream $k$ and the delayed TSM seeded at that point must diverge against the (possibly composite) post-change model $\mathcal{Q}_k$.

\begin{theorem}[Consistent PFA-controlled detectors]
\label{thm:consistency}
    Fix a change-point model $(P, \bs{\nu}, Q)$ with $P \in \mathcal{P}$ and $Q \in \mathcal{Q}$, with $\mathcal{Q}$ and $\mathcal{P}$ composite.
    Let $(\bs{\pi}_t)$ be a joint spending schedule and, for each stream $k \in [K]$, let $R^\pi_{tk}$ and $\detectork^\pi$ be as in \Cref{thm:globally_valid_detectors}.
    Suppose that for each $k \notin \mathcal{N}(\bs{\nu})$, the following hold $\mathbb{P}_{P, \bs{\nu}, Q}$-almost surely:
    \begin{enumerate}[(i)]
        \item \emph{(Non-degenerate schedule)} $\pi_{ik} > 0$ for some $i \in \mathbb{N}$;
        \item \emph{(Wealth is never zero)} $\Lambda^{(i)}_{tk} > 0$ for all $t \geq i$, for every such $i$;
        \item \emph{(Test-of-power-one)} $\prod_{j=\nu_k \vee i + 1}^{t} \Lambda^{(i)}_{jk} \rightarrow \infty$ as $t \rightarrow \infty$, for every such $i$.
    \end{enumerate}
    Then $\mathbb{P}_{P, \bs{\nu}, Q}\!\left(\detectork^\pi < \infty\right) = 1$ for every $k \notin \mathcal{N}(\bs{\nu})$.
    In particular, if (i)--(iii) hold for all $P \in \mathcal{P}$, $Q \in \mathcal{Q}$, and configurations of interest, then $\detector^\pi$ is a consistent, globally PFA-valid localized detector.
\end{theorem}
\noindent
The key condition of \Cref{thm:consistency} is (iii): that the constituent TSMs grow without bound after the change.
Canonically, mixture likelihood-ratios of one-parameter exponential families form tests of power one \citep{robbinsSiegmund74}.
In the next section, we derive tests of power one for two additional models for $\mathcal{P}_k$: Gaussian AR($p$) and distributions bounded to $[0,1]$.

\section{Marginal models and tests of power one}
\label{sec:marginal_models}

We now define two concrete model classes and construct, for each, delayed TSMs satisfying the conditions of \Cref{thm:consistency}.
A \textit{Gaussian AR($p$) model} allows within-stream temporal persistence and contemporaneous cross-stream dependence. 
It includes IID Gaussian streams ($p = 0$), univariate AR(1) ($K = 1$, $p = 1$), and discretizations of the generalized exponential Ornstein-Uhlenbeck process evaluated in \citet{lyu_2023} and \citet{lyu_2024}.
A \textit{bounded AR($p$) model} is fully nonparametric.
It posits only that the observations lie within $[0,1]$ (any known bounds are accomodated by rescaling) and that the (conditional) pre-change means of the process lie below some known threshold(s).
Detectors for this model are based on betting TSMs for bounded means \citep{waudby-smithRamdas24}.

% \Cref{thm:globally_valid_detectors,thm:eop_control,thm:consistency} require each delayed TSM $\left(M^{(i)}_{tk}\right)$ to be a TSM with respect to $\mathcal{F}$, not merely with respect to the marginal filtration $\mathcal{F}_{\cdot k}$, and this is a genuine restriction.
% A general Gaussian VAR($p$) with Granger-causal spillover---nonzero off-diagonal entries in some $\bs{\Phi}_j$---violates it in two ways.
% First, the conditional mean of stream $k$ given $\mathcal{F}_{t-1}$ depends on the lagged values of every stream, so an increment built from stream $k$'s own past does not integrate to one under $P$ and is not a TSM for the global filtration.
% Second, the marginal process of a VAR($p$) with spillover is ARMA rather than AR($p$), so a marginal AR($p$) likelihood ratio is misspecified even in isolation.
% Spillover also blurs the change-point model itself: if $(\bs{\Phi}_j)_{k\ell} \neq 0$ and stream $\ell$ changes, the conditional law of stream $k$ changes too, even when $\nu_k = \infty$, so the null set $\mathcal{N}(\bs{\nu})$ is no longer well defined.
% We therefore exclude spillover from the localization models below.
% Contemporaneous dependence, by contrast, is harmless and remains unrestricted throughout: the innovations at time $t$ are independent of $\mathcal{F}_{t-1}$, so correlation among them does not affect any conditional law given the global past.

\subsection{Gaussian AR($p$) marginals}
\label{sec:gaussian-VARp}

Let each stream follow a univariate AR($p$) recursion with a common innovation vector:
$$X_{tk} = \mu_k + \sum_{j=1}^p \phi_{jk} (X_{(t-j)k} - \mu_k) + \varepsilon_{tk}, \qquad \bs{\varepsilon}_t \overset{iid}{\sim} \mathcal{N}_K(\bs{0}, \bs{\Sigma}),$$
where $\bs{\mu} := \mathbb{E}[\bs{X}_t] \in \mathbb{R}^K$ is the \textit{long-run mean} and $\phi_{jk}$ is the lag-$j$ coefficient for stream $k$.
Stream $k$ is stationary if and only if the roots of $1 - \phi_{1k}z - \cdots - \phi_{pk}z^p = 0$ lie outside the unit circle.
This is a VAR($p$) model $\bs{X}_t = \bs{\mu} + \sum_j \bs{\Phi}_j(\bs{X}_{t-j} - \bs{\mu}) + \bs{\varepsilon}_t$ with every $\bs{\Phi}_j = \mathrm{diag}(\phi_{j1}, \ldots, \phi_{jK})$ diagonal, so there is no Granger-causal spillover.\footnote{
In a general Gaussian VAR($p$) with Granger-causal spillover, $\mathcal{F}_{t-1}$ depends on the lagged values of every stream, so an increment built from stream $k$'s own past does not integrate to one under $P$ and is not a TSM for the global filtration.
Spillover also blurs the change-point model itself: if $(\bs{\Phi}_j)_{k\ell} \neq 0$ and stream $\ell$ changes, the conditional law of stream $k$ changes too, even when $\nu_k = \infty$, so the null set $\mathcal{N}(\bs{\nu})$ is no longer well defined.
}
The \emph{conditional mean} at time $t$ in stream $k$ is $m_{tk} := \mu_k + \sum_{j=1}^p \phi_{jk}(X_{(t-j)k} - \mu_k)$, the conditional variance is $\sigma_k^2 := \Sigma_{kk}$, and the conditional distribution is Gaussian: $X_{tk} \mid \mathcal{F}_{t-1} \sim \mathcal{N}\!\left(m_{tk}, \sigma_k^2\right)$.

Now consider a simple change model $\mathcal{P} = \{P\}$, $\mathcal{Q} = \{Q\}$ in which only the long-run mean changes.
Writing $m^P_{tk}$ and $m^Q_{tk}$ for the two conditional means, the lagged observations enter both identically, so the \emph{hypothesized displacement} between them,
$$\Delta_k \;:=\; m^Q_{tk} - m^P_{tk} \;=\; \left(1 - \sum_{j=1}^p \phi_{jk}\right)\!\left(\mu^Q_k - \mu^P_k\right),$$
is a deterministic constant.
By the stationarity requirement, $\Delta_k \neq 0$ whenever $\mu^Q_k \neq \mu^P_k$.
The incremental log-likelihood ratio for stream $k$ is
$$\log \Lambda^{(i)}_{tk} = \frac{\Delta_k}{\sigma_k^2}\!\left(X_{tk} - m^P_{tk}\right) - \frac{\Delta_k^2}{2\sigma_k^2}.$$
The following proposition, proved in \Cref{proof:gaussian-power-one} follows from the law of large numbers and supplies condition (iii) of \Cref{thm:consistency}.

\begin{proposition}[Gaussian AR($p$) likelihood ratios are tests of power one]
\label{prop:gaussian-power-one}
    Fix a stream $k \notin \mathcal{N}(\bs{\nu})$ and suppose the true post-change process in that stream is AR($p$) with coefficients $\phi_{jk}$ and innovation variance $\sigma_k^2$, but with long-run mean $\mu^\star_k$, which need not equal the posited $\mu^Q_k$.
    Let $\delta_k := \left(1 - \sum_j \phi_{jk}\right)\!\left(\mu^\star_k - \mu^P_k\right)$ be the \emph{true displacement}.
    Then, for every start index $i$,
    $$\lim_{t \rightarrow \infty} \; \frac{1}{t} \sum_{j = \nu_k \vee i + 1}^{t} \log  \Lambda^{(i)}_{jk} \;=\; \frac{\Delta_k}{\sigma_k^2}\!\left(\delta_k - \frac{\Delta_k}{2}\right)
      \qquad \mathbb{P}_{P, \bs{\nu}, Q}\text{-a.s.},$$
    so the lagged TSM diverges to infinity almost surely whenever $\Delta_k\!\left(\delta_k - \Delta_k / 2\right) > 0$.
    If $Q$ is correctly specified then $\delta_k = \Delta_k$, the limit is the K-L divergence $\Delta_k^2 / (2\sigma_k^2)$, and the condition reduces to $\mu^Q_k \neq \mu^P_k$.
\end{proposition}
\noindent
Combined with \Cref{thm:consistency}, any spending schedule with $\pi_{tk} > 0$ for every $k \in [K]$ and some $t \in \mathbb{N}$ yields a consistent localized detector when $\mu_k^Q$ is correctly specified.
On the other hand, because consistency requires $\delta_k > \Delta_k / 2$ when $\Delta_k > 0$, a detector that overstates the post-change mean shift by more than a factor of two may never alarm, however large the true change.
In the next section, we give an example of a test of power one that does not require the post-change model to be fully specified.

\subsection{Bounded marginals}
\label{sec:Kcube-VARp}

Let $\bs{X}_t \in [0,1]^K$ for all $t$, and define the composite pre-change model
$$\mathcal{P} := \!\left\{P : \bs{X}_t \in [0,1]^K \text{ and } \mathbb{E}_P[X_{tk} \mid \mathcal{F}_{t-1}] \leq \eta_k \text{ for all } t \geq 1, k \in [K]\right\},$$
where $\bs{\eta} \in (0,1)^K$ and $\eta_k$ is a deterministic upper bound on the (conditional) pre-change mean of each stream.
The post-change model $\mathcal{Q}$ posits that $\mathbb{E}_Q[X_{tk} \mid \mathcal{F}_{t-1}] > \eta_k$.
This model class contains all bounded IID distributions with mean below $\bs{\eta}$, all bounded Markov processes satisfying the conditional bound, all bounded VAR($p$) processes whose conditional mean function stays below $\bs{\eta}$, processes with arbitrary drift, and processes with cross-stream dependence.

For each stream $k$ and start index $i$, choose a predictable bet sequence $ \left(\lambda^{(i)}_{tk}\right)_{t \geq i}$ with $\lambda^{(i)}_{tk} \in [0, 1/\eta_k]$, and define the delayed TSM
$$
M^{(i)}_{tk} := \prod_{j=i}^t \left[1 + \lambda^{(i)}_{jk}(X_{jk} - \eta_{k})\right],
$$
where the empty product equals 1 so that, for $t < i$, $M_{tk}^{(i)}=1$.
Under any $P \in \mathcal{P}$ and $t>i$, predictability of $\lambda^{(i)}_{tk}$ and the conditional-mean bound give
$$\mathbb{E}_P[M_{tk}^{(i)} \mid \mathcal{F}_{t-1}] = M_{(t-1)k}^{(i)} \cdot \!\left[1 + \lambda_{tk}^{(i)} \!\left(\mathbb{E}_P[X_{tk} \mid \mathcal{F}_{t-1}] - \eta_k\right)\right] \leq M_{(t-1)k}^{(i)},$$
so $\left(M^{(i)}_{tk}\right)$ is a (delayed) TSM for $\mathcal{P}$.

Because $\mathcal{Q}$ is composite, no single bet is optimal against every alternative, and a poorly chosen bet may fail to grow the TSM at all.\footnote{
A famous example is the Bernoulli SPRT with a mis-specified alternative mean \citep{wald45}.
}
Mixing over bets removes the choice.
Let $F$ be a probability measure on $(0, 1/\eta_k)$ with positive density $f$, and define the delayed \emph{mixture} betting TSM
\begin{equation}
\label{eqn:mixture_tsm}
    \int_0^{1/\eta_k} \prod_{j=i}^{t}\!\left[1 + u(X_{jk} - \eta_{jk})\right] f(u)du. 
\end{equation}
The following proposition, proved in \Cref{proof:mixture-betting-power-one}, shows that mixture betting TSM yields a test of power one under composite $\mathcal{Q}$, and hence a consistent detector by \Cref{thm:consistency}.
\begin{proposition}[Mixture betting TSMs yield tests of power one]
\label{prop:mixture-power-one}
    Fix a stream $k$ and suppose there is a $\Delta > 0$ with $\mathbb{E}_Q[X_{tk} \mid \mathcal{F}_{t-1}] \geq \eta_k + \Delta$ for all $t > \nu_{k}$.
    Let $\Lambda^{(i)}_{jk}$ be the increments of a mixture betting TSM as in (\ref{eqn:mixture_tsm}). 
    Then, for every start index $i$,
    $$\liminf_{t \rightarrow \infty} \; \frac{1}{t} \! \sum_{j = \nu_k \vee i + 1}^{t} \log \Lambda^{(i)}_{jk} \; \geq \; \frac{3\Delta^2}{16} \; > \; 0 \qquad \mathbb{P}_{P, \bs{\nu}, Q}\text{-a.s.},$$
    so the mixture TSM diverges almost surely.
\end{proposition}

\noindent
Condition (iii) of \Cref{thm:consistency} thus holds for any post-change model with a mean bounded away from $\eta_k$ by at least $\Delta$, providing a consistent PFA-controlled detector.

In practice we use a predictable plug-in bet rather than a mixture TSM, trading the guarantee of \Cref{prop:mixture-power-one} for computational and statistical efficiency.
We build on the AGRAPA bets of \citet{waudby-smithRamdas24},
$$\lambda_{tk} := 0 \vee \frac{\hat{\mu}_{k(t-1)} - \eta_k}{\hat{\sigma}_{k(t-1)}^2 + (\hat{\mu}_{k(t-1)} - \eta_k)^2} \wedge \frac{c}{\eta_k},$$
where $\hat{\mu}_{k(t-1)}$ and $\hat{\sigma}_{k(t-1)}$ are the lagged sample mean and standard deviation of stream $k$, and $c \in (0, 1]$ is a tuning parameter (e.g.\ $c = 0.9$).
These bets converge to the Kelly-optimal hindsight bets in the IID case \citep{waudby-smithRamdas24}, asymptotically producing a TSM that grows at an optimal rate.

Constructing $R_{tk}$ with adaptive bets produces a tradeoff between statistical and computational efficiency.
In particular, each delayed TSM $M_t^{(i)}$ could compute its own sequence of bets using the samples from $i$ to $t-1$.
However, this becomes computationally costly because it requires computing and storing a ragged array of $\mathcal{O}(t^2/2)$ bets for each of the $K$ TSMs.
On the other hand, using a single sequence will typically result in a large CAD because the sequence will `burn-in' to the pre-change distribution $P$ and adapt slowly to $Q$.
A middle ground is to compute a single sequence that ``forgets the past'' at some rate.
For AGRAPA, we let $\rho \in [0,1]$ and define $\hat{\mu}_{kt}^\rho := (1 - \rho) \hat{\mu}_{k(t-1)}  + \rho  X_{k(t-1)}$ and $\hat{\sigma}_{kt}^\rho = [(1 - \rho)  \hat{\sigma}^2_{k(t-1)} + \rho  (X_{k(t-1)} - \hat{\mu}_{k(t-1)})^2]^{1/2}$ as \emph{exponentially weighted moving average} (EWMA) mean and standard deviation estimates.
EWMA-AGRAPA simply substitutes these EWMA estimates for $\hat{\mu}_{k(t-1)}$ and $\hat{\sigma}_{k(t-1)}$.
As the memory parameter $\rho$ increases, more weight is given to recent observations, while a low value of $\rho$ produces estimates with a longer memory.
As a default we use $\rho = 0.1$, which gives EWMA-AGRAPA a memory of about 10 samples.
The tradeoff in betting computation and efficiency is explored further in \Cref{app:betting-strategies}, along with some additional strategies.

\section{Stream graphs}
\label{sec:graphs}

Graphs provide a useful tool to design an adaptive allowance for structured data streams.
Let $G := (\mathcal{V}, \mathcal{E}, \bf{A})$ be an undirected, edge-weighted graph whose vertex set $\mathcal{V} := \{1,\ldots,K\}$ is identified with the data streams, so that node $k$ carries stream $(X_{tk})_{t \in \mathbb{N}}$ and its change-point $\nu_k$.
The symmetric $K \times K$ weight matrix ${\bf A} := [a_{k\ell}]$ has non-negative entries with $a_{kk} := 0$, and $a_{k\ell} > 0$ if and only if $\{k, \ell\} \in \mathcal{E}$; larger weights encode stronger association.
We write $\partial (k) := \{\ell \in \mathcal{V} : a_{k\ell} > 0\}$ for the \emph{neighborhood} of node $k$.
We use graphs to model two key features of the data streams: dependencies and proximities.

A \emph{dependency graph} $G_d$ has binary edges, wherein $a_{k\ell} \in \{0,1\}$ records only the presence or absence of a dependency relationship.
In particular, $a_{k\ell} = 0$ indicates that the streams $(X_{kt})$ and $(X_{lt})$ are mutually independent and $a_{k\ell} = 1$ indicates they are dependent.
A \emph{clustered} graph is disconnected, so that $\mathcal{V}$ is partitioned into blocks $\mathcal{B}_1, \ldots, \mathcal{B}_M$ with $a_{k\ell} = 0$ whenever $k$ and $\ell$ lie in different blocks.
Accordingly, streams in $\mathcal{B}_i$ are independent of streams in $\mathcal{B}_j$ for $j \neq i$.

A \emph{proximity graph} $G_p$ is used to model the configuration $\bs{\nu}$: a large value of $a_{k\ell}$ means that changes at $k$ and $\ell$ tend to co-occur, so a change at $\ell$ should raise our suspicion of a change at $k$.
To generalize this idea, we introduce a graph distance $d_G(k, \ell) \in [0, \infty]$, which is a decreasing function of the path weights, set to $\infty$ when no path exists; generally, we let $d_{G}(k, \ell)$ be the smallest sum of the inverse edge weights over the shortest path(s) between $k$ and $\ell$.
The numeric values of the edge weights are ultimately used to determine how a shared error budget is allocated across streams (\Cref{sec:localization}).

% Both dependency and proximity graphs can be used to represent different aspects of the same change-point model.
% For instance, two streams $k$ and $l$ could have independent measurement noise ($a_{kl}^d = 0$), but proximities that suggest concurrent change-points ($a_{kl}^p$ is large).

% In the wastewater example, nodes represent water treatment facilities. Dependency edges could arise between facilities with the same sewersheds or governing authorities.
% In that case, the dependency graph is clustered such that blocks $\{\mathcal{B}_j\}_{j=1}^M$ represent municipalities.
% Proximity edges could be an actual measure of geographical distance, which influences the co-occurence of epidemic onset due to the physics of viral transmission.
% That is, if site $k$ and $l$ are nearby, then $a_{kl}$ is large and we might expect $|\nu_k - \nu_l|$ to be small.
% These features are leveraged by combining over the dependency graph or by modeling changes using the proximity graph.

A proximity graph naturally gives rise to a model on the configuration.
To illustrate, suppose a change originates at a \emph{source} node $k_0 \in \mathcal{V}$ at time $\nu_0 < \infty$ and propagates outward along the edges at a rate proportional to the weights.
Measuring $d_G$ in units of time, the resulting configuration is
$$\nu_k := \nu_0 + d_G(k_0, k), \qquad k \in \mathcal{V},$$
so that $\nu_{k_0} = \nu_0$ and the null streams $\mathcal{N}(\bs{\nu})$ are exactly the nodes unreachable from the source. Scaling all edge lengths by a common factor interpolates between the two change geometries described further in \Cref{sec:simulations}: as the factor tends to $0$ every reachable node changes at once, recovering \emph{dense} change on the source's component.
As the distance reaches $\infty$, only the source changes within any finite horizon, leading to \emph{sparse} change.
Unlike combining over a dependency graph, the error guarantees of the detectors we construct are not premised on the correctness of such a model: a more accurate model will improve efficiency, but an innaccurate model will not compromise validity.

\subsection{Graph-assisted spending processes}
\label{sec:adaptive_spending}

A proximity graph suggests directing the budget toward nodes near those
that show evidence of change.

Let the \emph{active set} at time $t$ be the nodes currently declared changed,
$$\mathcal{A}_t := \{k \in \mathcal{V} : \varphi_{tk} = 1\} = \{k \in \mathcal{V} : R^\gamma_{tk} > 1/\alpha\},$$
and let $d_G(k, \mathcal{A}) := \min_{j \in \mathcal{A}} d_G(k, j)$ be the graph distance from
node $k$ to the nearest active node, with $d_G(k, \emptyset) := \infty$. Fix a
\emph{proximity kernel} $\kappa : [0,\infty] \to [0, \infty)$, non-increasing and with
$\kappa(\infty) = 0$.
For instance, the exponential kernel $\kappa(d) = e^{-d/\xi}$ with bandwidth $\xi > 0$
and the hard cutoff $\kappa(d) = \mathbf{1}\{d \le r\}$ are natural choices. Define the
\emph{attention score}
$$u_{tk} := \kappa\!\left(d_G(k, \mathcal{A}_{t-1})\right) \cdot \mathbf{1}\{k \notin \mathcal{A}_{t-1}\},$$
and the \emph{proximity allowance}
$$\gamma_{tk} := \frac{1 - \zeta}{K} \;+\; \zeta \cdot \frac{u_{tk}}{\sum_{\ell \in \mathcal{V}} u_{t\ell}},
\qquad \zeta \in [0, 1),$$
with the convention $\gamma_{tk} := 1/K$ whenever $\mathcal{A}_{t-1} = \emptyset$, $\mathcal{A}_{t-1} = \mathcal{V}$, or
$\sum_\ell u_{t\ell} = 0$.

% The indicator in $u_{tk}$ excludes already-active nodes from competing for the
% $\zeta$-controlled bonus. A node $k \in \mathcal{A}_{t-1}$ has $d_G(k, \mathcal{A}_{t-1}) = 0$,
% the kernel's \emph{maximum} value, so without the exclusion an active node would keep
% absorbing the single largest share of the bonus for as long as it remains active---and this
% effect \emph{worsens}, rather than improves, as the kernel is sharpened (smaller $\xi$ or
% $r$), since $\kappa(0)$ stays fixed at its ceiling while the score of every other node shrinks
% toward it. That budget buys no further localization value, since the node has already been
% declared changed; excluding it redirects the entire bonus toward not-yet-detected nodes,
% weighted by their proximity to the active set. Active nodes still receive the uniform floor
% $(1-\zeta)/K$, so validity is untouched: \Cref{thm:globally_valid_detectors,thm:eop_control}
% apply to $(\gamma_{tk})$ exactly as they would to any other predictable allowance with
% $\sum_k \gamma_{tk} = 1$.

The allowance sums to one by construction and is predictable since $\mathcal{A}_{t-1}$ is
determined by $\left(R^\gamma_{(t-1)k}\right)_{k=1}^K$.
The \emph{focus} parameter $\zeta$ interpolates between two familiar regimes: $\zeta = 0$
returns the uniform allowance and hence the e-d-Bonferroni procedure, while $\zeta \to 1$
concentrates the entire budget on the neighborhood of the active set. Setting $\zeta < 1$ ensures
$\gamma_{tk} \ge (1-\zeta)/K > 0$ for every $k$ and $t$, so that every stream gets some budget and each detector remains consistent if the constituent TSMs correspond to tests of power one (\Cref{thm:consistency}).
To construct a joint spending schedule, we can just multiply a graph-structured allowance by any univariate schedule
$(\tilde{\pi}_t)$, setting $\pi_{tk} := \tilde{\pi}_t \gamma_{tk}$, which satisfies
$\sum_t \sum_k \pi_{tk} = \sum_t \tilde{\pi}_t = 1$.

\subsection{Combining over a dependency graph}
\label{sec:combining}

We can use combining functions to flexibly collapse streams over a dependency graph and form a powerful test of a global null.
Let $(M_{tk})_{k=1}^K$ be a list of marginal TSMs constructed from each data stream, and suppose $a_{kj} = 0$ in the dependency graph so that $(X_{tk})$ and $(X_{tj})$ are independent.
Then $M_{tj} \times M_{tk}$ is also a TSM.
In fact, taking products is a valid and powerful way to combine any number of marginal TSMs \citep{vovkWang2021}.
On the other hand, if $a_{kj} = 1$, then $(M_{tj} + M_{tk})/2$ is a TSM.
In general, a (weighted) average of any number of dependent TSMs is a TSM.\footnote{
In fact, any predictable mixture strategy including a universal portfolio \citep{cover1991, ekEtal23} can be used to combine dependent TSMs, and may improve their efficiency compared to averaging.
}

Suppose our goal is to test the global null (i.e. without localization) and that the streams follow a clustered dependency graph $G_d$, with $\mathcal{V}$ partioned by $\{\mathcal{B}_i\}_{i=1}^M$.
The combined TSM
$$M_t := \prod_{i=1}^M \sum_{k \in \mathcal{B}_i} M_{tk} / |\mathcal{B}_i|$$
yields a valid and powerful TSM for $\mathcal{P}$, which can be pushed through \Cref{thm:globally_valid_detectors} (as the $K = 1$ case, after collapsing) to control the ARL or PFA to any desired level.
However, the dependency graph \emph{must} be accurate, in the sense that it properly partitions dependent and independent streams, in order for the detector to be valid.
If the graph claims two streams are independent but they are in fact dependent, the detector is invalid.
If the dependency structure is uncertain, the safest strategy to test the global null is to combine by averaging.
It is always possible to use combining to collapse any group of streams to a single TSM by product or average combining, and then localize detections across the combined streams.

\section{Simulations}
\label{sec:simulations}

\subsection{Joint Detection}

We evaluate the efficiency of our proposed detectors in a simulation study of AR($p$) processes:
$$\bs{X}_{t} = \bs{\mu} + \sum_{j=1}^p \bs{\phi}^T_{j} ( \bs{X}_{t-j} - \bs{\mu}) + \bs{\varepsilon}_{t}.$$
The fact that $\bs{\phi}^T_{j}$ are written as vectors indicates there is no cross-stream Granger causality.
We gather the coefficients into a $K \times p$ matrix $\bs{\Phi} = \bs{\Phi}_0 = \bs{\Phi}_1 = [\bs{\phi}_1, \ldots , \bs{\phi}_p]$ with elements $\phi_{kj}$ that do not change after the change-point $\nu$.
In these simulations, we enforce that the coefficients are identical across streams so that $\bs{\phi}_j = \phi_j \bs{1}$.
The innovations $\bs{\varepsilon}_{t} \overset{iid}{\sim} \mathcal{N}_K(\bs{0}, \bs{\Sigma})$ are multivariate Gaussian, where $\bs{\Sigma}$ does not change at $\nu$.
Note that the streams are independent of one another when $\bs{\Sigma}$ is diagonal.

We vary the number of streams $K \in \{2,10\}$ and the order $p \in \{0,1\}$.
The model posits that the pre-change mean shifts from $\bs{\mu}_0 = 0.3 \times \bs{1}_K$ to $\bs{\mu}_1$ at $\nu \in \{10, 1000\}$, where $\mu_{1k} > \mu_{0k}$ for at least one $k \in [K]$.
The true post-change mean is denoted $\bs{\mu}_1$ and the true magnitude of the change is $\delta := \|\bs{\mu}_1 - \bs{\mu}_0\|_2 \in [0.01, 0.2]$, represented by a discretized grid of size 20.
For any given magnitude, the changes are ``sparse" (concentrated on $\mu_{11}$) or ``dense" (spread evenly throughout $\bs{\mu}_1$).
All detectors controlled the ARL to level $1/\alpha = 10000$.
We compute (i) an `oracle detector' that knows and plugs-in the true VAR pre and post-change models to compute the LR increments; (ii) a `mis-specified detector' that uses the VAR model but plugs in $\bs{\mu}_1 + .1$, positing a speciously large post-change mean compared to the truth; (iii) and `bounded detectors' that posit the upper bound $\bs{\eta} \leq 0.3$ on the pre-change mean in the $K$-cube model of \Cref{sec:Kcube-VARp}. 
The bounded detectors use multiplication or averaging to combine across streams and use EWMA-AGRAPA with $\rho = 0.1$ and $c = 0.75$.
We estimate the true CAD and ARL across 300 simulations, capping the streams at $t = 3000$ (we also estimate the \emph{power} as the probability of making a detection after $\nu$ but before $t=3000$).

\begin{figure}
    \centering
    \includegraphics[width=0.7\linewidth]{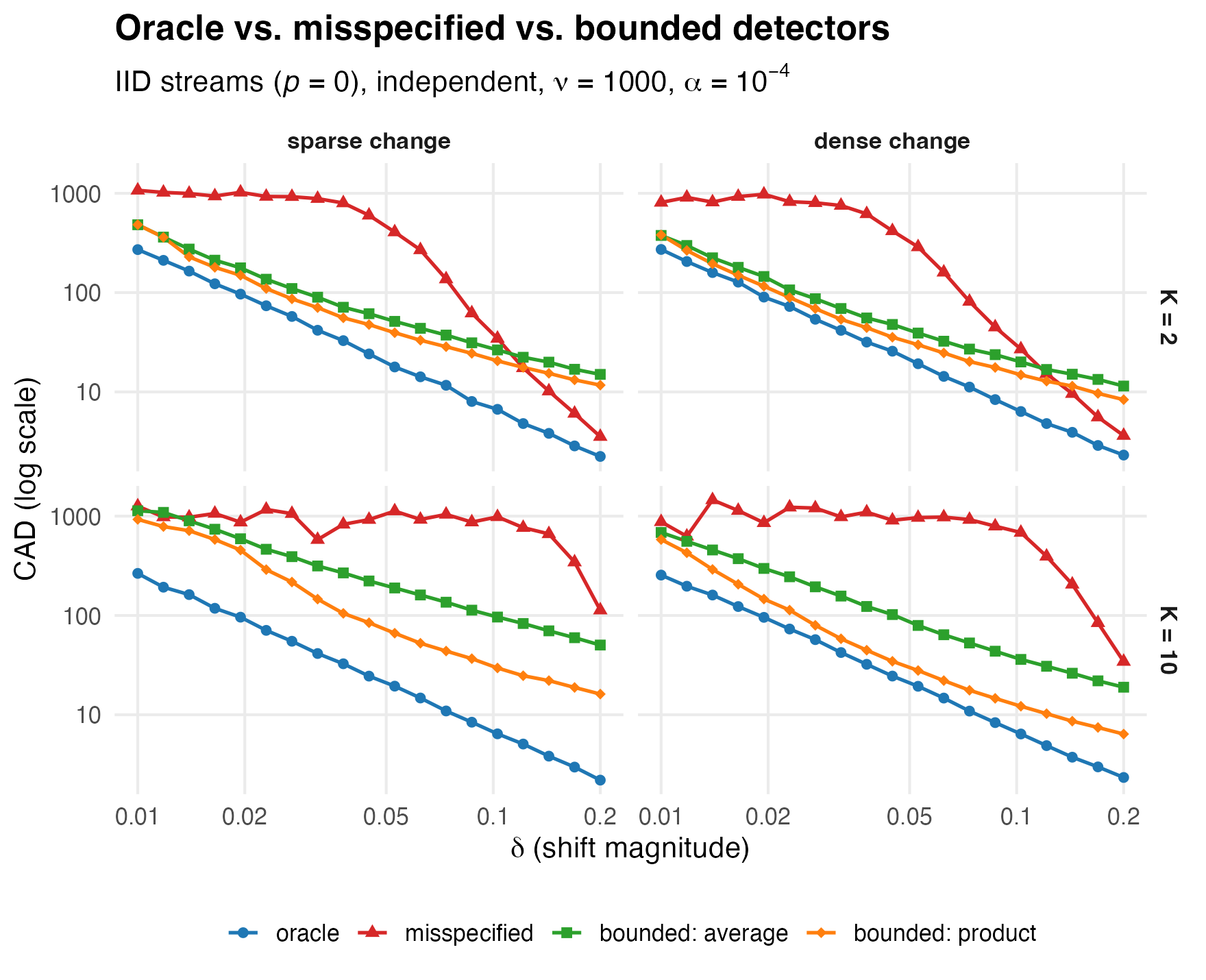}
    \caption{Conditional average delay (Y-axis; log scale) for joint detectors constructed from various TSMs (colors) plotted across the overall shift in the mean vector pre and post change (x-axis). The number of streams appear in the rows, while the columns reflect whether the shift concentrates on one coordinate (sparse) or is diffused across streams (dense). The oracle detector (blue) uses the true joint likelihood for the pre and post change distributions. The misspecified detector (red) uses the true joint likelihoods except that the post-change mean is overestimated by 0.1. 
    The bounded detectors use EWMA-AGRAPA bets to adapt to the post-change distribution, and are combined across streams by taking their products (orange) or averages (blue). 
    CAD = conditional average delay; IID = independent and identically distributed.}
    \label{fig:joint_detectors}
\end{figure}

\Cref{fig:joint_detectors} plots the CAD of the joint detectors over the total shift magnitude $\delta$ in different regimes where the data are independent both within and across streams. 
\Cref{tab:joint-cad} displays CAD estimates as a table for a representative slice of shifts $\delta$ and for both early changes $\nu = 10$ and late changes $\nu = 1000$.
The oracle detector achieves the lowest CAD by a significant margin, especially when $K$ is large and when the change is sparse. 
Product combining has a large efficiency advantage over average combining, and that advantage grows as the number of streams increases. 
The mispecified Gaussian VAR detector is almost always worse than the bounded mean TSM, and average combining sacrifices efficiency compared to product combining, especially in the large $K$ regime.

\begin{table}[t]
\centering
\label{tab:joint-cad}

\begin{tabular}{rr llll}
\toprule
$\nu$ & $\delta$ & Oracle & Misspecified & Bounded (avg.) & Bounded (prod.) \\
\midrule
\multicolumn{6}{l}{\textbf{$K = 2$, Sparse}} \\
\multirow{3}{*}{10} & 0.01 & 312 & 1342 & 692 & 586 \\
 & 0.05 & 19 & 473 & 102 & 61 \\
 & 0.20 & 2 & 4 & 33 & 20 \\
\multirow{3}{*}{1000} & 0.01 & 271 & 1071 & 482 & 483 \\
 & 0.05 & 18 & 407 & 51 & 39 \\
 & 0.20 & 2 & 4 & 15 & 12 \\
\midrule
\multicolumn{6}{l}{\textbf{$K = 2$, Dense}} \\
\multirow{3}{*}{10} & 0.01 & 331 & 1570 & 589 & 454 \\
 & 0.05 & 19 & 314 & 80 & 48 \\
 & 0.20 & 2 & 4 & 26 & 15 \\
\multirow{3}{*}{1000} & 0.01 & 272 & 809 & 376 & 381 \\
 & 0.05 & 19 & 288 & 39 & 30 \\
 & 0.20 & 2 & 4 & 11 & 8 \\
\midrule
\multicolumn{6}{l}{\textbf{$K = 10$, Sparse}} \\
\multirow{3}{*}{10} & 0.01 & 303 & 1805 & 1848 & 1263 \\
 & 0.05 & 19 & 1744 & 373 & 75 \\
 & 0.20 & 2 & 112 & 122 & 20 \\
\multirow{3}{*}{1000} & 0.01 & 265 & 1260 & 1133 & 927 \\
 & 0.05 & 19 & 1125 & 189 & 66 \\
 & 0.20 & 2 & 113 & 50 & 16 \\
\midrule
\multicolumn{6}{l}{\textbf{$K = 10$, Dense}} \\
\multirow{3}{*}{10} & 0.01 & 304 & 1644 & 1053 & 625 \\
 & 0.05 & 20 & 1501 & 177 & 39 \\
 & 0.20 & 2 & 35 & 48 & 11 \\
\multirow{3}{*}{1000} & 0.01 & 255 & 877 & 685 & 581 \\
 & 0.05 & 19 & 968 & 79 & 28 \\
 & 0.20 & 2 & 34 & 19 & 6 \\
\bottomrule
\end{tabular}
\caption{Conditional average delay (CAD) of the four joint detectors from Section~7.1,
  at $\delta \approx$ 0.01, 0.05, 0.20,
  for IID streams ($p=0$), independent streams, and both an early ($\nu = 10$) and late
  ($\nu = 1000$) change-point; the $\nu = 1000$ rows are the slice visualized in
  Figure~\ref{fig:joint_detectors}. 
  All detectors control the ARL at level
  $1/\alpha = 10000$; entries are estimates over 300 replications, rounded to the nearest integer.}
\end{table}

\subsection{Localization}
\label{sec:sim-localization}

\begin{figure}
    \centering
    \includegraphics[width=0.7\linewidth]{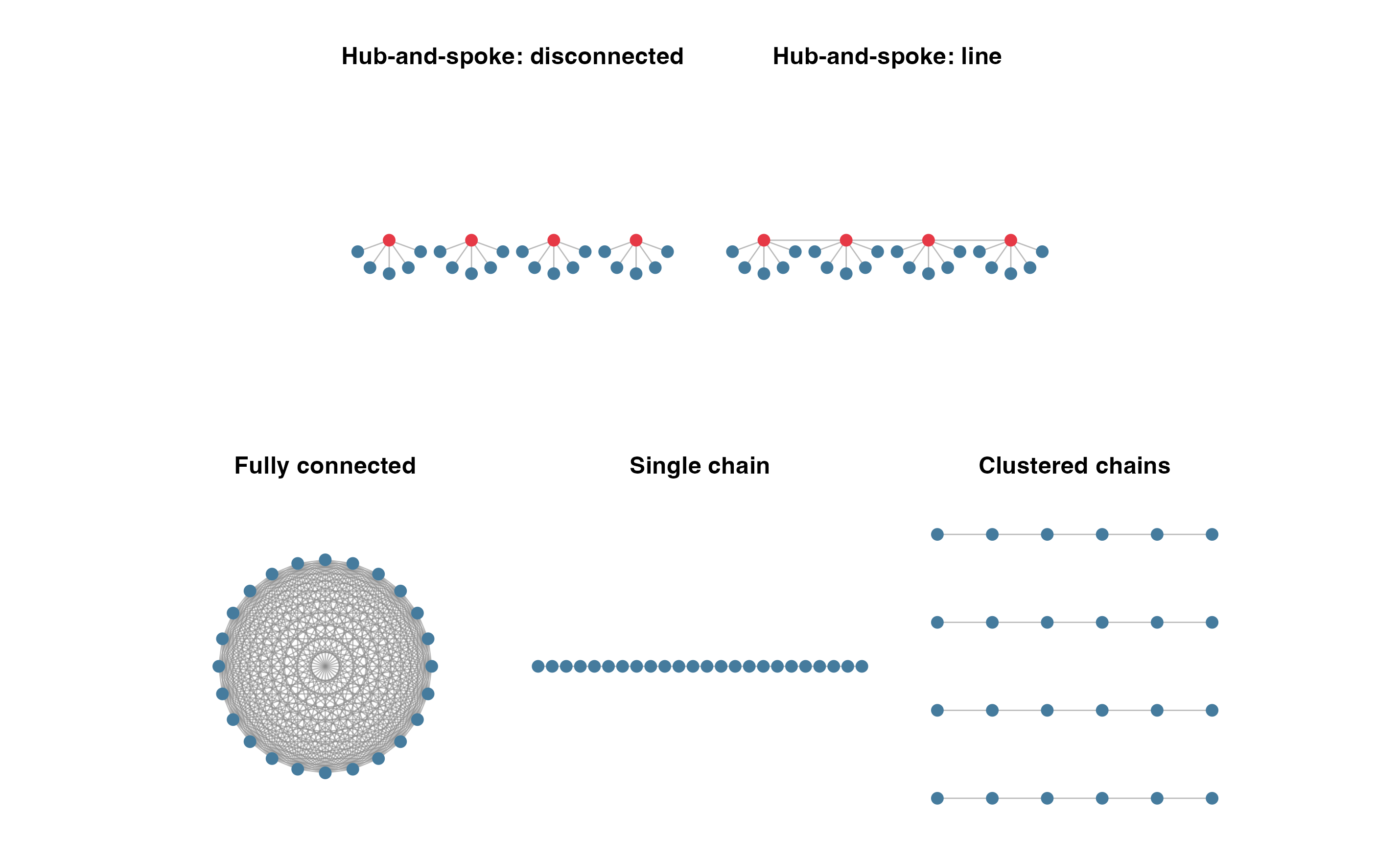}
    \caption{Graph topologies for the localization simulations with $K = 24$ streams.
}
    \label{fig:graphs}
\end{figure}

We evaluate the graph-structured adaptive allowance of \Cref{sec:adaptive_spending} in a
simulation study of independent Gaussian streams whose change-points follow the propagation model described in \Cref{sec:graphs}: a change originates at a source node $k_0$ at time $\nu_0$
and spreads outward along a fixed proximity graph $G$. 
Each stream is a bounded $K$-cube betting TSM (\Cref{sec:Kcube-VARp}), built from EWMA-adapted AGRAPA-style bets on data with pre-change mean $\eta_k = 0.3$, innovation
SD $0.06$, and a post-change mean shift of $\Delta = 0.06$ applied at each stream's own
$\nu_k$; streams are conditionally independent given the configuration. 
All detectors are
the adaptive localized detector of \Cref{sec:adaptive_spending}, controlling the global ARL
at level $1/\alpha = 1000$.
We evaluated localization under 5 graph topologies: linear hub-and-spoke, disconnected hub-and-spoke, fully connected, a single chain, and a cluster of disconnected chains; all with unit edge weights (see \Cref{fig:graphs}).
In each case, the source node $k_0$ was randomly drawn from $\mathcal{V}$. 
We varied the propagation speed via a scale factor: \emph{fast}
    ($\mathrm{scale} = (N - \nu_0)/50$), under which every reachable node changes shortly after $\nu_0$ (leading to dense change); and \emph{slow} ($\mathrm{scale} = 0.7(N-\nu_0)$), under which only the source and its immediate neighbors change within the horizon, while farther nodes never do (leading to sparse change).
We set the focus parameter $\zeta \in \{0, 0.8\}$, with $\zeta = 0$ producing the e-d-Bonferroni baseline and $\zeta = 0.8$ producing graph-informed spending. 
The graph-informed spending used an exponential kernel with bandwidth $\xi = 1.5$.

We compared four spending allowances constructed from this common machinery:
``Uniform" is the $\zeta = 0$ case, corresponding to the e-d-Bonferroni baseline.
``Graph-correct" uses $\zeta = 0.8$ with the proximity allowance of \Cref{sec:adaptive_spending}, computed on the true proximity graph $G$ that generated the propagation.
``Graph-misspecified" is the same $\zeta = 0.8$ construction, but computed on a graph whose edge weights are all scaled down by a factor of 3 relative to $G$, so the detector reacts as if the change propagates three times faster than it really does.
Finally, ``oracle" is a static (time-invariant) allowance that serves as a kind of efficiency benchmark but is not a usable procedure: it requires knowing in advance the set of streams $\{k : \nu_k \le N\}$ that will change within the monitoring horizon. 
The oracle splits 95\% of the budget equally across the known changing set, and splits the remaining 5\% equally among the rest. 
It falls back to the uniform allowance whenever the changing set is either empty or is the whole graph (e.g. under fast propagation, where every reachable node changes in the horizon). 
Unlike the two graph-informed allowances, the oracle never revises its spending in response to which streams have already fired.

Under the null, we estimate the global ARL and the empirical probability of any alarm within the horizon. 
When a change occurs, we estimate the total conditional average delay $\mathrm{CAD}$ (summed over streams with $\nu_k \le N$, and, for each such stream,
averaged only over replications in which it is not falsely flagged before its own $\nu_k$), the mean fraction of truly-changing streams ever detected within the horizon, and
the fraction already flagged at three checkpoints after $\nu_0$, capturing the accumulating
number of detections over time. We use $N=3000$, $\nu_0 = 500$, and 300 replications per scenario.

\begin{figure}
    \centering
    \includegraphics[width=0.9\linewidth]{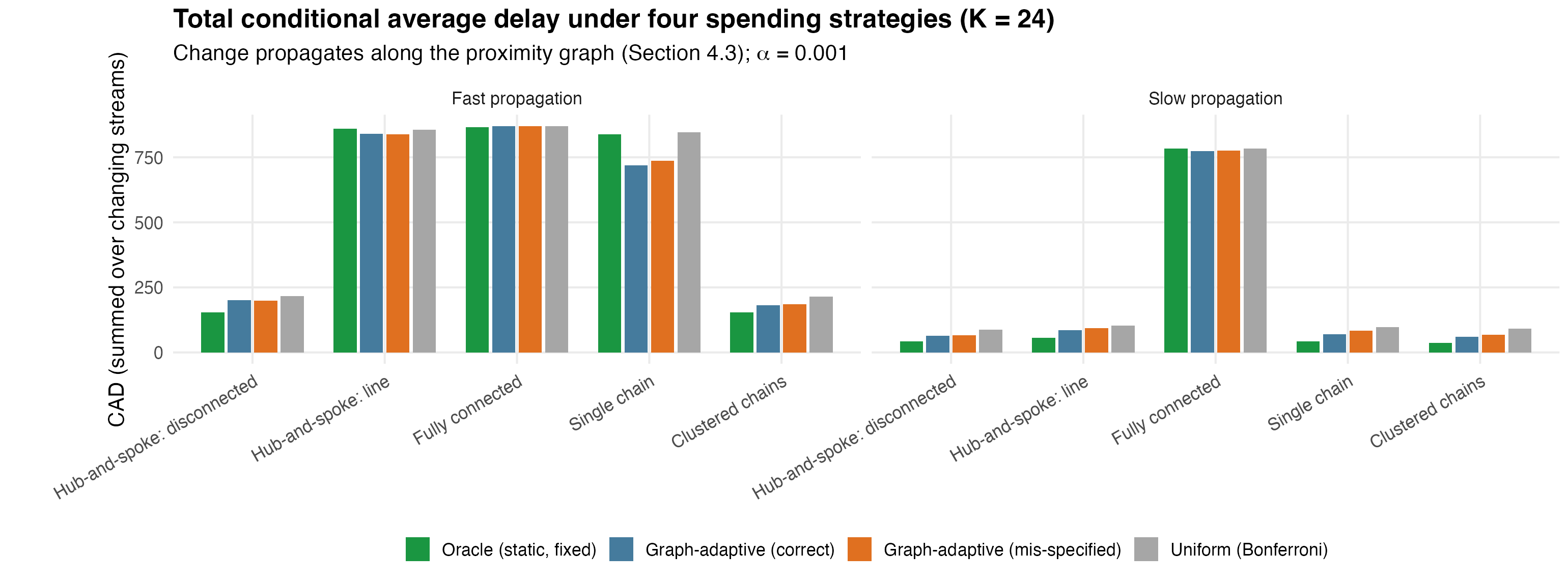}
    \caption{Total conditional average delay (CAD; y-axis) of various  allowances (colors) over different graph topologies (x-axis) structuring 24 data streams. 
    The left panel reflects average delays when changes propagate quickly from the randomly sampled source node; the right panel is the same but for slow propagation. 
    The CAD is evaluated by summing over streams that change within the horizon, so scenarios with more changes (fast propagation and more connectivity) tend to have produce CADs. 
    In the fully connected graph, every stream changes at about the same time (after the source has changed), so there is little advantage to targeting. 
    }
    \label{fig:localization_cad}
\end{figure}

\Cref{fig:localization_cad} plots the total CADs of the different allowances under different graph scenarios. 
The graph-adaptive schedules generally attain a lower CAD than the Bonferonni allowance, even when mis-specified, but it depends on the graph structure.
The linear and hub-and-spoke graphs tend to favor the adaptive methods because changes propogate in an orderly way along the nodes.
The fully connected, unweighted graph provides no advantage because the change propagates simultaneously to every other node.
The static oracle allowance is not always sharper than the graph-adaptive allowances, for instance in the single linear change under fast propagation. 
In that case, every node changes within the monitoring horizon, so the oracle falls back to a uniform allowance.

\section{Application: Multi-site viral monitoring}
\label{sec:wastewater}

Wastewater-based epidemiology is a public health strategy that monitors diseases by regularly measuring the concentration of pathogen genetic material in municipal wastewater. 
Because viral shedding into sewage can precede clinical case reporting by days to weeks \citep{peng2025}, a multi-site surveillance network can provide an early warning of emerging or resurgent outbreaks, helping triage public-health resources.
In this case, $X_{tk}$ represents the viral concentration at site $k$ in epidemiological week $t$, and decision makers would like to identify when and where $(\bs{X}_t)$ shifts out of a state of control (e.g., an endemic state). 

We use the dataset published by the Public Health Agency of Canada through the National Wastewater Monitoring of Pathogens (NWMP) project,\footnote{
\url{https://health-infobase.canada.ca/wastewater/modelling.html}} which aggregates weekly measurements of three respiratory viruses (COVID-19, influenza, and RSV) from monitoring sites across every Canadian province and territory. 
Each site represents a node. 
A dependency graph might group sites into task-relevant clusters for combining (\Cref{sec:combining}), for instance by shared sewersheds, provincial boundary, or governing health authority.
A proximity graph can support adaptive spending (\Cref{sec:adaptive_spending}) to localize changes.

We focus on a proximity graph model here, as the physics of viral transmission suggest a graph propagation mechanism:
an outbreak starting in one community tends to reach nearby communities through infectious vectors before it reaches distant ones. 
Thus, we should expect $\nu_k$ and $\nu_\ell$ to be close whenever sites $k$ and $\ell$ are close in an appropriate sense. 
A simple proximity graph uses geographic distance between sites as the edge weight; 
a richer graph might incorporate travel time, shared airsheds or watersheds, or seasonal population flow information to better proxy transmission rates.
\Cref{fig:wastewater-proximity} shows a proximity graph for the $K = 13$ sites used in the pipeline below, with edge weight given by the great-circle distance between sites. 
A graph-aware allowance (\Cref{sec:adaptive_spending}) run on this graph will redirect attention towards geographically nearest neighbors of sites that have alarmed.
We emphasize that the proximity graph and its accuracy do not affect the validity of the resulting detectors: the ARL, PFA, or EOP are controlled at level $\alpha$ no matter the graphical model.
However, validity \emph{does} depend critically on whether the pre-change model $\mathcal{P}$ reflects a meaningful state of control.
Presently, there are a number of design and measurement challenges that separate this illustration from a validated surveillance tool, including seasonality and stationarity of the true signals, random and systematic variability in sampling and laboratory assay, temporal and spatial heterogeneity in water volume, and infrastructure differences across sites \citep{joung2023}. 
We detail extant limitations and their ramifications for monitoring further in our discussion.

% [restructure] proximity-graph figure moved to the introduction (\Cref{fig:wastewater-proximity})

\begin{figure}
    \centering
    \includegraphics[width=\linewidth]{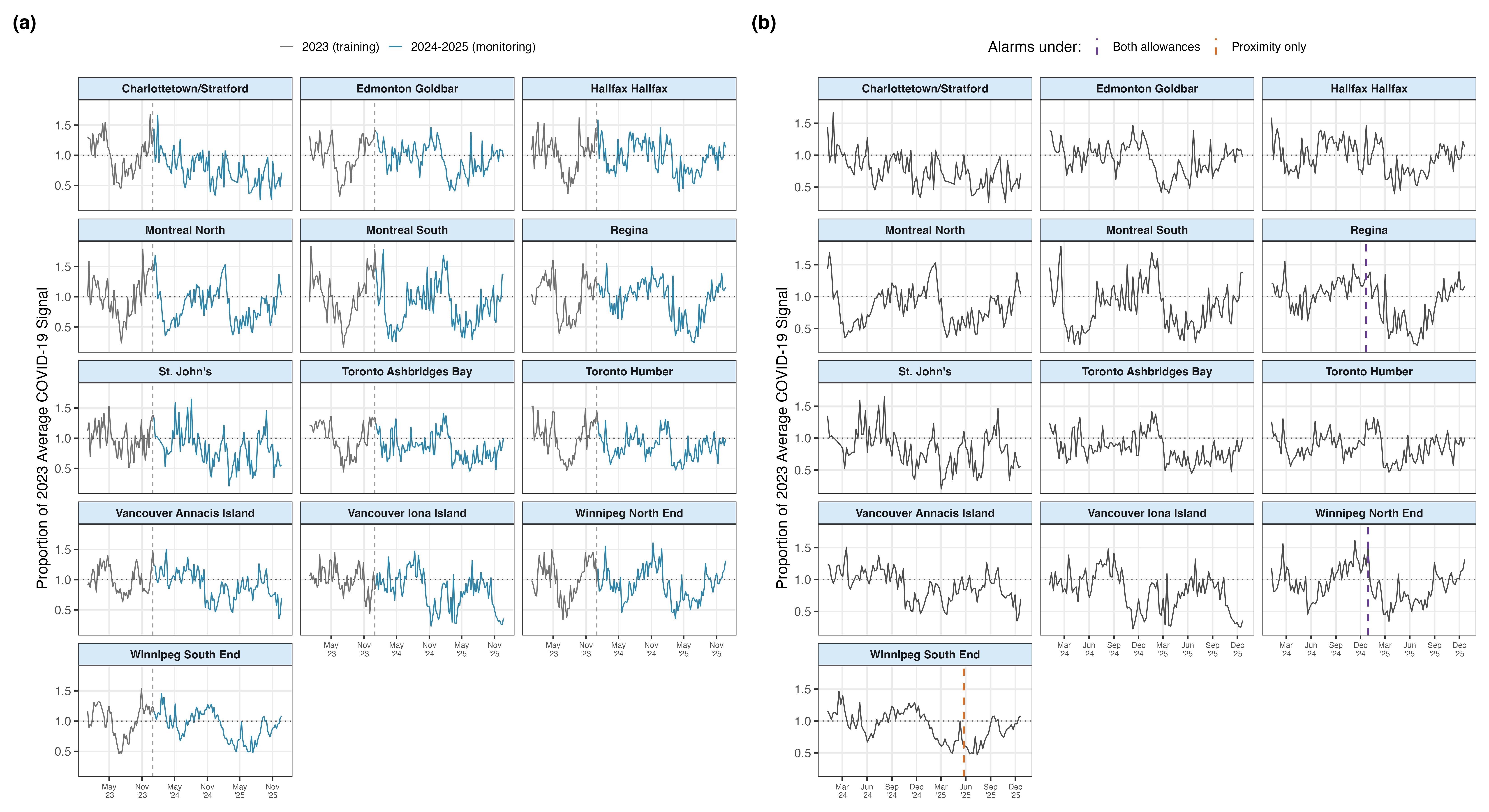}
    \caption{Graph-aware localized detection of COVID-19 wastewater signals at $K=13$ Canadian NWMP sites from 2023 to 2025. Each site's raw weekly COVID-19 concentration (covN2) is $\log(1+X)$-transformed and normalized by its own 2023 average, so a value of 1 (dotted line) represents that site's typical 2023 level. 
    (Panel a) Normalized signal at each site across the full window; grey marks the 2023 training period, blue marks the 2024–2025 monitoring period, and the dashed vertical line marks the train/monitor split. 
    (Panel b) The same 2024–2025 monitoring-period signal, annotated with detection dates from two spending allowances controlling the same global average run length ($\alpha = 1/52$, one false alarm per year): a uniform (e-d-Bonferroni) allowance and a graph-aware proximity allowance built from the great-circle distance between sites (exponential kernel, $\xi = 200$ km, focus parameter $\zeta = 0.9$). 
    Regina and Winnipeg North End cross the detection threshold under both allowances on the same dates (purple); Winnipeg South End — 5 km from Winnipeg North End, the closest pair of distinct sites in the network — crosses only under the proximity allowance (orange), five months after its neighbor's alarm, once the graph-aware allowance had redirected spending toward it.}
    \label{fig:wastewater_signals}
\end{figure}

We select NWMP sites enrolled by January 2023 and observed through January 2026, with at least 80\% complete weekly data over that window for both the COVID-19 marker and RSV, leaving $K = 13$ sites spanning nine metropolitan areas from Vancouver to St.\ John's (\Cref{fig:wastewater-proximity}). 
A few weeks were missing sporadically, and we linearly interpolated their values from adjacent, observed weeks at the same site.
We treat the 2023 data as a training set, and run bounded TSM detectors on the 2024--2025 data for each site.
Specifically, we first transformed the raw concentrations by the $\log(1 + x)$, maintaining positivity but while smoothing out the skew. 
We then normalized by the empirical average of the 2023 data at each site (\Cref{fig:wastewater_signals}a). 
Thus, $X_{tk}$ represents the logged COVID-19 concentrations measured at site $k$ in week $t$ as a proportion of their 2023 average, which is naturally bounded below by 0 allowing us to use bounded mean TSM \Cref{sec:Kcube-VARp} for nonparametric increments. 
The pre-change mean at each site was specified as $\eta_k := 1$. 
To allow rapid response to threshold exceedences, we use EWMA-AGRAPA with a short-term memory ($\rho :=0.7$), giving high weight to recent weeks. 
The resulting increments are sensitive to measurements exceeding the 2023 average.
We input these TSMs to compute sequences $R_{tk}^{\gamma}$ with two spending allowances: a uniform allowance reproducing the e-d-Bonferroni procedure and a proximity allowance from the great-circle-distance-weighted graph of \Cref{fig:wastewater-proximity}. 
The proximity allowance used an exponential kernel chosen to concentrate weight on sites in the same city or nearby cities (bandwidth $\xi = 200 \mbox{ km}$), and a sharp focus parameter $\eta = 0.9$. 
We compare each sequence to the ARL threshold $1/52$ to produce a localized detector with no more than one expected false alarm per year across sites.

\Cref{fig:wastewater_signals}b plots the resulting detections over the viral series from 2024--2025.
Three nearby sites in Regina and Winnipeg alarm: Regina on December 22nd 2024, Winnipeg North End on December 29th 2024, and Winnipeg South End on May 25th 2025.
The Winnipeg South End site only alarms under the proximity allowance, not the uniform allowance, reflecting the extra budget from its proximity to the December alarms.

\section{Discussion}
\label{sec:discussion}

We presented new procedures for sequential change-point detection that leverage spending processes to improve efficiency when simultaneously monitoring multiple data streams.
Spending processes increase the efficiency of localization by encoding information about which streams are likely to change together.
We showed that spending allowances produce ARL-valid detectors and spending schedules produce PFA-valid detectors, and that PFA-valid detectors are consistent when the corresponding schedules place some weight on every stream and the underlying TSMs yield tests of power 1. 
We introduced proximity graphs as a useful model for constructing an adaptive spending process.
In simulations over various graph topologies, a more accurate graph lead to more efficient localization in terms of the total conditional average delay. 
We also explored the efficiency of joint detection using product and average combining functions: multiplying baseline test supermartingales generated a manyfold increase in efficiency over average combining, especially when jointly monitoring many streams.
We demonstrated the use of our localization algorithm in wastewater based epidemiology, where the proximity graph encodes geographic distances between monitoring sites. 
Compared to a uniform allowance (Bonferonni correction), the graph-aware proximity allowance made one additional detection, at a neighboring site to ones that had already alarmed.

The primary purpose of our case study was to illustrate the novel methodology we describe here. 
There are various limitations in the wastewater data that must be addressed before any monitoring algorithm can be relied upon for routine public health decision making. 
First of all, authorities need to define a meaningful state of control for the pre-change model. 
Currently, there is no consensus baseline for wastewater viral load: endemic viral levels drift over time even in the absence of a genuine outbreak, and what counts as a meaningful departure is an unresolved question in the WBE literature \citep{joung2023}. 
Our choice to define the state of control from the 2023 average was reasonable and avoided parametric assumptions, but it is not clear that elevations above an annual average lead to meaningful, actionable alarms. 
In general, results will be highly sensitive to the choice of pre-change model.
Furthermore, sampling and analysis vary both spatially and temporally across sites by collection method (composite vs. grab sampling), shipping and storage conditions, and laboratory processing (subsampling, homogenization, instrument and human error), adding noise that is not obviously exchangeable across streams and may include systematic bias.
Structurally, the nature of wastewater infrastructure---including catchment size, population served, and whether a site's sewer system is separate or combined with storm water runoff---differs from site to site and shapes how a population viral load translates into measured concentrations.
Weather also effects measurements:
Water level change from rain and snow melt can dilute viral signals to different degrees, while temperature and pH affect viral RNA degradation in transit.
Moreover, sites came online at different times and intermittently missed weeks of data. 
We addressed this by imposing completeness criteria rather than using all available sites, but more complete and standardized sampling will improve coverage.
The proximity graph that we used (based on geographic distance) is a crude proxy for real transmission rates. 
While these rates are variable and difficult to pin down, better proxies might come from refined information on transit times or population flows between nodes. 
Finally, there are no ground-truth change-points for us to verify against. 
The three alarms we raised can be checked for plausibility against known epidemic waves, but not validated against a true $\bs{\nu}$.
Independently validating an algorithm against real change-points or expert investigation (root-cause analysis) into declarations is critical to ensuring its utility in realworld decision making.

Our methods can be extended to control error metrics in multiple testing, which are explored extensively in \citet{dandapanthula25}.
In more detail, we can define a \emph{monitoring rule} $\bs{\varphi}_t = (\varphi_{tk})_{k=1}^K$ using a localized S-R statistic with allowance $\gamma$ as $\varphi_{tk} := 1\{R^\gamma_{tk} > 1/\alpha\}$.
Unlike a detector, a monitoring rule may revise itself so that $\varphi_{tk} = 1$ need not imply $\varphi_{sk} = 1$ for $s > t$.
A \emph{false detection} at time $t$ occurs if $\varphi_{tk} = 1$ but $\nu_k > t$.
The \emph{false detection rate} (FDR) is the expected ratio of false detections to total detections at time $t$;
the \emph{family-wise error rate} (FWER) is the probability of one or more false detections in any stream at time $t$;
and the \emph{per-family error rate} (PFER) is the expected number of false detections at time $t$.
Any procedure with finite ARL has trivial worst-case Type~I error, since under the global null any declaration is false.
Because of this impossibility, \citet{dandapanthula25} constructed a new family of error metrics called the error over patience (EOP), defined for the PFER as
$$\mathrm{EOP}(\bs{\varphi}) := \sup_{P \in \mathcal{P}} \sup_{\bs{\nu} \in (\mathbb{N} \cup \infty)^K} \; \sup_{\tau \in \mathbb{N}} \; \frac{\mathbb{E}_{P, \bs{\nu}, Q}\!\left[\sum_{k=1}^K \varphi_{\tau k}\, \mathbf{1}\{\nu_k > \tau\}\right]}{\mathbb{E}_{P, \bs{\nu}, Q}[\tau]}.$$
\noindent
The EOP the expected number of false declarations at $\tau$ divided by the \emph{patience} $\mathbb{E}_{P, \bs{\nu}, Q}[\tau]$, i.e., the expected stopping time.
Bounding $\mathrm{EOP}(\bs{\varphi}) \le \alpha$ forces few false declarations when we stop early (low patience) and relaxes as the monitoring rule is allowed to run longer.
The global ARL that we examine is the EOP evaluated only under the global null and at the first-alarm time.
In \Cref{app:eop_control} we show that modifying our procedures from detectors to monitoring rules allows for EOP control when using a spending allowance.
The uniform allowance $\gamma_{tk} = 1/K$ recovers the e-d-Bonferroni guarantee of \citet[Thm.~5.3]{dandapanthula25}.
As we found in \Cref{sec:sim-localization}, a graph-aware allowance may increase total-CAD efficiency when the model on the configuration is approximately correct.

\bibliographystyle{apalike}
\bibliography{cpd_bib.bib}

\appendix

\section{Proofs}

% \begin{remark}
% With $K = 1$ and $w_t = \pi_t$ a deterministic spending schedule, claim 2 exhibits $R^\pi_t = \sum_{i \leq t} \pi_i M^{(i)}_t$ as a convex sub-combination of TSMs on the same filtration, hence itself (upper bounded by) a TSM for $\mathcal{P}$; Ville's inequality then delivers the classical PFA guarantee directly, as in Part 2 of \Cref{thm:globally_valid_detectors} below.
% \end{remark}

% \subsection{Proof of \Cref{prop:lrt_is_tsm}}
% For a likelihood ratio sequence $(L_t)$,
% $$\mathbb{E}_P \left [\Lambda_t \mid \mathcal{F}_{t-1} \right ] = \int \frac{f_Q(\bs{x} \mid \mathcal{H}_t)}{f_P(\bs{x}\mid \mathcal{H}_t)} f_P(\bs{x}\mid \mathcal{H}_t) d\bs{x} = \int f_Q(\bs{x} \mid \mathcal{H}_t) d \bs{x} = 1,$$
% so
% $$\mathbb{E}_P[L_t \mid \mathcal{F}_{t-1}] = \mathbb{E}_P \left [\Lambda_t \mid \mathcal{F}_{t-1} \right ] L_{t-1} =  L_{t-1} ~~\Box$$

\subsection{Proof of Theorem~\ref{thm:globally_valid_detectors}}
\label{app:proof_globally_valid_detectors}

Let $(w_{tk})$ be $\mathcal{F}$-predictable weights such that $0 \leq w_{tk} \leq 1$, and let $R_{tk} := \sum_{i=1}^{t} w_{ik} M^{(i)}_{tk}$ with $R_{0k} := 0$.
For every $P \in \mathcal{P}$ we have
\begin{equation}
\label{eq:spending-bound}
    \mathbb{E}_P\!\left[R_{tk} \mid \mathcal{F}_{t-1}\right] = \sum_{i=1}^{t} w_{ik}\, \mathbb{E}_P\!\left[M^{(i)}_{tk} \mid \mathcal{F}_{t-1}\right] \;\leq\; \sum_{i=1}^{t-1} w_{ik}\, M^{(i)}_{(t-1)k} + w_{tk} \;=\; R_{(t-1)k} + w_{tk},
\end{equation}
since $M^{(t)}_{(t-1)k} =1$ by convention.
Taking $w$ as a spending allowance ($w = \gamma$) or spending schedule ($w = \pi$) gives the two parts. 

\paragraph{Part 1: Global ARL} Define $S_t := \sum_{k=1}^K R^\gamma_{tk}$ with $S_0 = 0$. For any $P \in \mathcal{P}$, applying \eqref{eq:spending-bound} to each stream and summing gives
\begin{align*}
  \mathbb{E}_{P, \infty}\!\bigl[S_t \,\big|\, \mathcal{F}_{t-1}\bigr]
  &= \sum_{k=1}^K \sum_{i=1}^{t} \gamma_{ik}\, \mathbb{E}_{P, \infty}\!\bigl[M^{(i)}_{tk} \,\big|\, \mathcal{F}_{t-1}\bigr] \\
  &\le \sum_{k=1}^K \bigl(R^\gamma_{(t-1)k} + \gamma_{tk}\bigr)
   \;=\; S_{t-1} + 1,
\end{align*}
using the allowance constraint $\sum_{k=1}^K \gamma_{tk} = 1$ in the final equality.
It follows that
\[
  \mathbb{E}_{P, \infty}[S_t - t \mid \mathcal{F}_{t-1}] \;\le\; S_{t-1} - (t-1),
\]
so $(S_t - t)_{t \ge 0}$ is a supermartingale under every $P \in \mathcal{P}$, started at 0.
Two regularity conditions make Doob's optional stopping theorem applicable.
First, the expected value of $S_t$ is always finite: $\mathbb{E}_{P, \infty}[S_t] \leq \mathbb{E}_{P, \infty}[S_{t-1}] + 1$, so $\mathbb{E}_{P, \infty}[S_t] \leq t < \infty$ for every $t$ by induction.
Second, for each $n \in \mathbb{N}$, $D \wedge n$ is a bounded stopping time. 
Optional stopping for supermartingales at bounded stopping times then gives
\[
  \mathbb{E}_{P, \infty}\!\left[S_{D \wedge n} - (D \wedge n)\right] \;\le\; \mathbb{E}_{P, \infty}[S_0 - 0] \;=\; 0.
\]
Each $R^\gamma_{tk} \geq 0$, so $S_t \geq 0$ for all $t$.
On the event $\{D \leq n\}$, some stream $k^\star \in [K]$ has triggered by time $D$, so
\[
  S_{D \wedge n} \;=\; S_D \;=\; \sum_{k=1}^K R^\gamma_{D k} \;\ge\; R^\gamma_{D k^\star} \;>\; \frac{1}{\alpha}.
\]
Combining,
\[
  \mathbb{E}_{P, \infty}[D]  \;\geq \; \mathbb{E}_{P, \infty}[D \wedge n] %\geq \mathbb{E}_{P, \infty}[D \wedge n]
  \;\ge\; \mathbb{E}_{P, \infty}\!\left[S_{D \wedge n}\right]
  \;\ge\; \mathbb{E}_{P, \infty}\!\left[S_{D \wedge n} \mathbf{1}\{D \leq n\}\right]
  \;\ge\; \frac{1}{\alpha}\, \mathbb{P}_{P, \infty}(D \leq n), % \geq \frac{1}{\alpha},
\]
for all $P \in \mathcal{P}$ and $\alpha \in (0,1)$. 
% As a result,
% $$
%  \mathbb{E}_{P, \infty}[D]  \;\ge\; \frac{1}{\alpha}\, \mathbb{P}_{P, \infty}(D \leq n),
% $$ 
Letting $n\to\infty$ yields $\mathbb{E}_{P, \infty}[D] \;\ge\;   \frac{1}{\alpha}$.

\paragraph{Part 2: Global PFA}
Define $S_t := \sum_{k=1}^K R^\pi_{tk}$ with $S_0 = 0$, and let
$B_t := \sum_{i=1}^t \sum_{k=1}^K \pi_{ik}$ with $B_0 := 0$ be the \emph{cumulative
budget} spent by time $t$.
The schedule constraint gives $0 \le B_t \le 1$
for all $t$, and predictability of $(\bs{\pi}_{t})$ implies $B_t$ is
$\mathcal{F}_{t-1}$-measurable. For any $P \in \mathcal{P}$,
\begin{align*}
  \mathbb{E}_{P, \infty}\!\bigl[S_t \,\big|\, \mathcal{F}_{t-1}\bigr]
  &= \sum_{k=1}^K \sum_{i=1}^{t} \pi_{ik}\, \mathbb{E}_{P, \infty}\!\bigl[M^{(i)}_{tk} \,\big|\, \mathcal{F}_{t-1}\bigr] \\
  &\le \sum_{k=1}^K \bigl(R^\pi_{(t-1)k} + \pi_{tk}\bigr)
   \;=\; S_{t-1} + (B_t - B_{t-1}),
\end{align*}
by \eqref{eq:spending-bound},
so $(S_t - B_t)$ is a supermartingale under $\mathcal{P}$ starting at 0 (it may be negative). Define
$Z_t := (S_t - B_t) + 1$. Since $R^\pi_{tk} \ge 0$ and $B_t \le 1$, $Z_t \geq 0$ and $Z_0 = 1$. 
By the predictability of $B_t$,
\[
  \mathbb{E}_{P, \infty}[Z_t \mid \mathcal{F}_{t-1}]
    \;=\; \mathbb{E}_{P, \infty}[S_t \mid \mathcal{F}_{t-1}] + (1 - B_t)
    \;\le\; S_{t-1} + (B_t - B_{t-1}) + (1 - B_t)
    \;=\; Z_{t-1},
\]
so $(Z_t)$ is a non-negative supermartingale starting at $1$.
Now, $R^\pi_{tk} \le S_t \le Z_t$ for every $k \in [K]$ and $t \in \mathbb{N}$, which establishes that the event
$\{\min_k \detectork < \infty\} \implies \{\exists~ t : Z_t > 1/\alpha\}$.
Hence, for all $P \in \mathcal{P}$ and $\alpha \in (0, 1)$, 
\[
  \mathbb{P}_{P, \infty}\!\bigl(\min_k \detectork < \infty\bigr) \;\leq\; \mathbb{P}_{P, \infty}\!\bigl(\exists~ t \in \mathbb{N} : Z_t > 1/\alpha\bigr) \;\leq\; \alpha,
\]
by applying Ville's inequality. \qed

\subsection{Proof of \Cref{thm:consistency}}
\label{app:proof_consistency}

\begin{proof}
The theorem follows simply because a TSM yielding a test of power 1 diverges to infinity, and $R_{tk}^\pi$ is a non-negative weighted sum of such TSMs.
Formally, fix $k \notin \mathcal{N}(\bs{\nu})$ and abbreviate $\mathbb{P} := \mathbb{P}_{P, \bs{\nu}, Q}$.
By construction,
$R^\pi_{tk} = \sum_{i=1}^{t} \pi_{ik}\, M^{(i)}_{tk}$ and $M^{(i)}_{tk} = \prod_{j=i}^{t} \Lambda^{(i)}_{jk},$ so for any fixed $i \leq t$,
$$R^\pi_{tk} \;\geq\; \pi_{ik}\, M^{(i)}_{tk}.$$
Let $\Omega_0$ be the almost-sure event on which conditions (i)--(iii) of \Cref{thm:consistency} hold, and fix a sample path $\omega \in \Omega_0$.
Here and below, $\omega$ denotes a single realization of the data, and $\pi_{ik}(\omega)$, $\Lambda^{(i)}_{jk}(\omega)$, and $M^{(i)}_{tk}(\omega)$ are the deterministic sequences it produces.
By (i) there is some index $i = i(\omega) \in \mathbb{N}$ with $\pi_{ik}(\omega) > 0$.
We claim $M^{(i)}_{tk}(\omega) \rightarrow \infty$ as $t \rightarrow \infty$.
Indeed, if $i > \nu_k$, then $\nu_k \vee i = i$ and $M^{(i)}_{tk} = \prod_{j=i}^{t} \Lambda^{(i)}_{jk} \rightarrow \infty$ directly by (iii) since the TSM's entire history is post-change.
If instead $i \leq \nu_k$, then $\nu_k \vee i = \nu_k$ and, for $t > \nu_k$,
$$M^{(i)}_{tk}(\omega) = \left( \prod_{j=i}^{\nu_k} \Lambda^{(i)}_{jk}(\omega) \right) \prod_{j=\nu_k+1}^{t} \Lambda^{(i)}_{jk}(\omega) \;\longrightarrow\; \infty,$$
since the first factor is a strictly positive number by (ii) and the second factor diverges by (iii).
Thus
$R^\pi_{tk}(\omega) \;\geq\; \pi_{ik}(\omega)\, M^{(i)}_{tk}(\omega) \rightarrow \infty,$
so $R^\pi_{tk}(\omega) > 1/\alpha$ for some finite $t$ and hence $\detectork^\pi(\omega) < \infty$.
Since $\mathbb{P}(\Omega_0) = 1$, this gives $\mathbb{P}(\detectork^\pi < \infty) = 1$ for every $k \notin \mathcal{N}(\bs{\nu})$.
\end{proof}

\subsection{Proof of \Cref{prop:gaussian-power-one}}
\label{proof:gaussian-power-one}
\begin{proof}
The increments do not depend on the start index, so write $\Lambda_{jk} := \Lambda^{(i)}_{jk}$; and since each $\Lambda_{jk}$ is strictly positive and finite, deleting or adjoining finitely many factors changes neither the limit nor the divergence.
It therefore suffices to treat $t^{-1}\sum_{j = \nu_k+1}^{t} \log \Lambda_{jk}$.

For $t > \nu_k$ the true process satisfies $X_{tk} = m^\star_{tk} + \varepsilon_{tk}$, where $m^\star_{tk}$ is the conditional mean built from $\mu^\star_k$ and the realized lags.
Since the lagged observations enter $m^\star_{tk}$ and $m^P_{tk}$ identically, $m^\star_{tk} - m^P_{tk} = \delta_k$, and
$$X_{tk} - m^P_{tk} = \delta_k + \varepsilon_{tk}, \qquad \varepsilon_{tk} \overset{iid}{\sim} \mathcal{N}(0, \sigma_k^2).$$
Substituting into the increment,
$$\log \Lambda_{tk} = \frac{\Delta_k}{\sigma_k^2}\!\left(\delta_k - \frac{\Delta_k}{2}\right) + \frac{\Delta_k}{\sigma_k^2}\, \varepsilon_{tk},$$
so $\left(\log \Lambda_{tk}\right)_{t > \nu_k}$ is an i.i.d.\ Gaussian sequence with mean $\Delta_k(\delta_k - \Delta_k/2)/\sigma_k^2$ and variance $\Delta_k^2 / \sigma_k^2$, both finite.
The strong law of large numbers gives the stated limit and the sum diverges to $+\infty$ when the mean is positive, which is ensured by $\Delta_k(\delta_k - \Delta_k/2) > 0$.
Correct specification sets $\mu^\star_k = \mu^Q_k$, so $\delta_k = \Delta_k$ and the mean becomes $\Delta_k^2 / (2\sigma_k^2)$, positive if and only if $\Delta_k \neq 0$, which holds if and only if $\mu^Q_k \neq \mu^P_k$.
\end{proof}

\subsection{Proof of \Cref{prop:mixture-power-one}}
\label{proof:mixture-betting-power-one}

\begin{proof}

Fix the stream $k$ and the start index $i$, and write $n := \nu_k \vee i$.
Since $F$ is supported on $(0, 1/\eta_k)$ and $P$ and $Q$ are supported on $[0,1]$, every factor satisfies
$1 + u(X_{jk} - \eta_k) \geq 1 - u \eta_k > 0$ and $1 + u(X_{jk} - \eta_k) \leq 1/\eta_k$.
Thus $M^{(i)}_{tk} \in (0, \infty)$ for every $\eta_k$, its increments
$\Lambda^{(i)}_{tk} = M^{(i)}_{tk} / M^{(i)}_{(t-1)k}$ are strictly positive, and
$$\sum_{j = n+1}^{t} \log \Lambda^{(i)}_{jk} = \log M^{(i)}_{tk} - \log M^{(i)}_{nk},$$
where the subtracted term is a fixed, finite random variable.
It therefore suffices to prove $\liminf_{t} t^{-1} \log M^{(i)}_{tk} \geq 3\Delta^2/16$ almost surely.

\paragraph{Step 1: Restrict the mixture.}
Let $A := [\Delta/4, \Delta/2]$, and note that $\Delta \in (0,1)$ so
$A \subset (0, 1/2] \subset (0, 1/\eta_k)$. 
Since $F$ places density on every open subinterval of $[0,1]$, $F(A) > 0$.
Discarding the rest of the mixture and splitting the product at $n$,
$$
M^{(i)}_{tk} \;\geq\; \int_A \prod_{j=i}^{t} \left[1 + u(X_{jk} - \eta_k)\right] f(u)du
  \;\geq\; c \int_A \prod_{j=n+1}^{t} \left[1 + u(X_{jk} - \eta_k)\right] f(u)du ,
$$
where $c := \left(1 - \eta_k \Delta / 2\right)^{n - i + 1} > 0$, since for any 
$u \in A$, using $1 + u(X_{jk} - \eta_k) \geq 1 - u\eta_k \geq 1 - \eta_k\Delta/2$.

\paragraph{Step 2: Move the logarithm inside.}
Write $\Pi(u) := \prod_{j=n+1}^{t}\left[1 + u(X_{jk} - \eta_k)\right]$, and define weights $w(u) := \mathbf{1}\{u \in A\} / F(A)$ satisfying $\int w \, dF = 1$. Integrating over $w \, dF$ is averaging against a probability measure, so Jensen's inequality applies:
$$\log \int_A \Pi \, dF \;=\; \log F(A) + \log \int \Pi \, w \, dF
  \;\geq\; \log F(A) + \int \log \Pi \; w \, dF
  \;=\; \log F(A) + \sum_{j=n+1}^{t} g_{jk},$$
where 
$$
g_{jk} := \frac{1}{F(A)} \int_A \log\!\left[1 + u(X_{jk} - \eta_k)\right] f(u)du
$$
is $\mathcal{F}_j$-measurable.

\paragraph{Step 3: Bound the conditional drift.}
Fix $j > \nu_k$ and $u \in A$, and put $\lambda :=u(X_{jk} - \eta_k)$.
Since $X_{jk} \in [0,1]$, $\eta_k \leq 1$ and $u \leq \Delta/2 \leq 1/2$, we have $|\lambda| \leq u \leq 1/2$.
Note that $\log(1+\lambda) \geq \lambda - \lambda^2$ for $\lambda > -1/2$, and $\lambda^2 \leq u^2$ because
$|X_{jk} - \eta_k| \leq 1$.
Taking conditional expectations under $Q$ and using 
$\mathbb{E}_Q[X_{jk} \mid \mathcal{F}_{j-1}] - \eta_k \geq \Delta$,
$$\mathbb{E}_Q\!\left[\log\!\left(1 + u(X_{jk} - \eta_k)\right) \mid \mathcal{F}_{j-1}\right] 
\;\geq\; \mathbb{E}_Q\!\left[ \lambda - \lambda^2 \mid \mathcal{F}_{j-1}\right] 
\;\geq\; u\Delta - u^2  = \frac{\Delta^2}{4}- \left(u-\frac{\Delta}{2}\right)^2  \;\geq\; \frac{3\Delta^2}{16},
$$
since $ \left(u-\frac{\Delta}{2}\right)^2  \le \frac{\Delta^2}{16}$ for $u\in A$.
Averaging over $A$ preserves the bound, so $\mathbb{E}_Q[g_{jk} \mid \mathcal{F}_{j-1}] \geq 3\Delta^2/16$.

\paragraph{Step 4: A strong law for the remainder.}
Since $|u(X_{jk}-\eta_k)| \leq 1/2$ uniformly in $j$ and $u \in A$, $g_{jk}$ is an average over values in $[\log(1/2), \log(3/2)]$. 
This implies $|g_{jk}| \leq \log 2$, so
$\left(g_{jk} - \mathbb{E}_Q[g_{jk} \mid \mathcal{F}_{j-1}]\right)_{j > n}$ is a bounded martingale difference sequence.
Since the variance cannot exceed the second moment, $\mathbb{V}_Q[g_{jk} \mid \mathcal{F}_{j-1}] = \mathbb{E}_Q\!\left[\left(g_{jk} - \mathbb{E}_Q[g_{jk} \mid \mathcal{F}_{j-1}]\right)^2 \mid \mathcal{F}_{j-1}\right] \leq (\log 2)^2$, and
$\sum_{j} j^{-2} \mathbb{V}_Q[g_{jk} \mid \mathcal{F}_{j-1}] < \infty$
almost surely. 
The strong law of large numbers for martingale difference sequences (e.g., \citet{chow1965local}) gives
$$\frac{1}{t}\sum_{j=n+1}^{t} \left(g_{jk} - \mathbb{E}_Q[g_{jk} \mid \mathcal{F}_{j-1}]\right) \longrightarrow 0
  \qquad \mathbb{P}_{P, \bs{\nu}, Q}\text{-a.s.}$$

\paragraph{Step 5: Combine.}
Steps 1 and 2 give $\log M^{(i)}_{tk} \geq \log\!\left(c\, F(A)\right) + \sum_{j=n+1}^{t} g_{jk}$, where the
first term is a fixed finite random variable.
Dividing by $t$ and applying Steps 3 and 4,
$$\liminf_{t \rightarrow \infty} \frac{1}{t} \log M^{(i)}_{tk}
  \;\geq\; \liminf_{t \rightarrow \infty} \frac{1}{t} \sum_{j=n+1}^{t} \mathbb{E}_Q\!\left[g_{jk} \mid \mathcal{F}_{j-1}\right]
  \;\geq\; \frac{3\Delta^2}{16} \;>\; 0
  \qquad \mathbb{P}_{P, \bs{\nu}, Q}\text{-a.s.},$$
which is the claim; in particular $M^{(i)}_{tk} \rightarrow \infty$ almost surely.
\end{proof}

\section{Betting comparison}
\label{app:betting-strategies}

Section~6.2 builds the bounded detector's per-stream TSM from a predictable bet sequence
$(\lambda_{tk})$, and notes a tradeoff between statistical and computational efficiency: a
detector that recomputes AGRAPA bets on the delayed TSM $M_t^{(i)}$ from each starting index $i$
adapts quickly after a change but costs $O(t^2/2)$ per stream, while a single online sequence is
cheap but ``burns in'' to the pre-change distribution, adapting slowly and costing statistical efficiency. 
Before fixing
EWMA-AGRAPA as the default for the multistream simulations of Section~7.1, we compared five betting
strategies for a single bounded stream, isolating their statistical (CAD) and computational (wall-clock) performance as a function of the post-change mean shift $\delta$.

\begin{figure}[t]
  \centering
  \includegraphics[width=\textwidth]{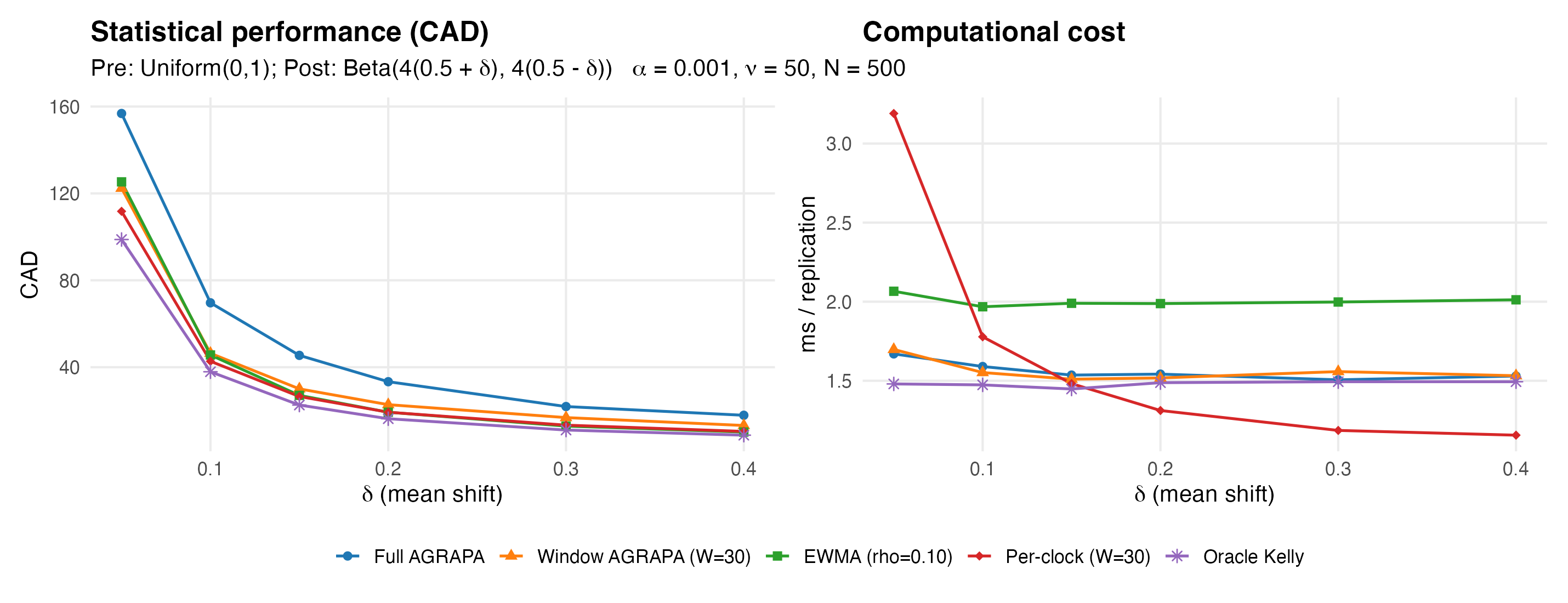}
  \caption{Statistical and computational performance of the five betting strategies as a function of the post-change mean shift $\delta$ (X-axis). The left panel shows the conditional average delay (CAD) on the Y-axis. The right panel
    wall-clock computation time per replication on the Y-axis.}
  \label{fig:bounded-cad-and-time}
\end{figure}

The data-generating process is univariate and bounded on $[0,1]$: pre-change observations are
$\mathrm{Uniform}(0,1)$ (mean $\eta = 0.5$), and post-change observations are
$\mathrm{Beta}(4(0.5+\delta), 4(0.5-\delta))$, giving a post-change mean of $0.5 + \delta$ for
$\delta \in \{0.05, 0.10, 0.15, 0.20, 0.30, 0.40\}$. The change occurs at $\nu = 50$ within a
horizon of $N = 500$ observations, and all detectors control the ARL at level
$1/\alpha = 1000$. We compare:
\begin{itemize}
  \item \textbf{Full AGRAPA}: the AGRAPA bet of \citet{waudby-smithRamdas24} computed from
    the complete history since the detector started (no windowing).
  \item \textbf{Window AGRAPA ($W=30$)}: AGRAPA restricted to the 30 most recent observations.
  \item \textbf{EWMA ($\rho=0.10$)}: the exponentially weighted moving-average bet of Section~6.2, with memory parameter $\rho = 0.1$ (an effective memory of about 10 observations).
  \item \textbf{Per-clock ($W=30$)}: rather than sharing one adaptive bet across all active TSMs, each active TSM $\{M_t^{(i)}\}_{i \le t}$ is tracked and recomputes its own windowed ($W=30$) AGRAPA bet from its own start time, and $R_t = \sum_{i=1}^t M_t^{(i)}$ is computed directly, without collapsing to a single recursion.
  \item \textbf{Oracle Kelly}: a fixed, non-adaptive bet set to the Kelly-optimal
    value $\lambda^\star$ for the true post-change $\mathrm{Beta}$ distribution at each $\delta$.
    This strategy is infeasible in practice as it requires knowing $Q$ in advance.
\end{itemize}
Figure~\ref{fig:bounded-cad-and-time} displays CAD and
per-replication computation time, averaged over 500 replications.
Full AGRAPA has the highest CAD, consistent with
the burn-in effect anticipated in Section~6.2: because its bet pools pre- and post-change data without discounting, it adapts to $Q$ more slowly than the windowed, EWMA, or per-clock
alternatives, all of which track the oracle bound closely as $\delta$ grows. Computation time is
roughly flat in $\delta$ for the four strategies that process the full length-$N$ path to build their increments up front; the exception is the per-clock strategy, whose cost falls sharply with
$\delta$ because its recursion is evaluated online and terminates as soon as it fires, so larger (easier to detect) shifts are cheaper to run to completion as implemented.

% \begin{table}[t]
% \centering
% \caption{Conditional average delay (CAD) and per-replication computation time
%   for the five betting strategies compared in the bounded-mean simulation study,
%   as a function of the post-change mean shift $\delta$.
%   Pre-change: $\mathrm{Uniform}(0,1)$; post-change: $\mathrm{Beta}(4(0.5+\delta), 4(0.5-\delta))$;
%   $\eta = 0.5$, $\nu = 50$, $N = 500$, $\alpha = 0.001$; averages over 500 replications.}
% \label{tab:bounded-strategy}
% \begin{tabular}{l r rr}
% \toprule
% Strategy & $\delta$ & CAD & Comp.\ time (ms) \\
% \midrule
% \multirow{6}{*}{Full AGRAPA} & 0.05 & 156.8 & 1.67 \\
%  & 0.10 & 69.7 & 1.59 \\
%  & 0.15 & 45.5 & 1.54 \\
%  & 0.20 & 33.3 & 1.54 \\
%  & 0.30 & 21.9 & 1.51 \\
%  & 0.40 & 17.9 & 1.53 \\
% \midrule
% \multirow{6}{*}{Window AGRAPA ($W=30$)} & 0.05 & 122.4 & 1.70 \\
%  & 0.10 & 46.4 & 1.55 \\
%  & 0.15 & 30.0 & 1.51 \\
%  & 0.20 & 22.8 & 1.52 \\
%  & 0.30 & 16.8 & 1.56 \\
%  & 0.40 & 13.2 & 1.53 \\
% \midrule
% \multirow{6}{*}{EWMA ($\rho=0.10$)} & 0.05 & 125.3 & 2.07 \\
%  & 0.10 & 45.6 & 1.97 \\
%  & 0.15 & 27.0 & 1.99 \\
%  & 0.20 & 19.3 & 1.99 \\
%  & 0.30 & 12.9 & 2.00 \\
%  & 0.40 & 10.2 & 2.01 \\
% \midrule
% \multirow{6}{*}{Per-clock ($W=30$)} & 0.05 & 111.8 & 3.19 \\
%  & 0.10 & 42.7 & 1.78 \\
%  & 0.15 & 26.5 & 1.48 \\
%  & 0.20 & 19.3 & 1.31 \\
%  & 0.30 & 13.3 & 1.19 \\
%  & 0.40 & 10.4 & 1.16 \\
% \midrule
% \multirow{6}{*}{Oracle Kelly} & 0.05 & 98.8 & 1.48 \\
%  & 0.10 & 37.9 & 1.47 \\
%  & 0.15 & 22.6 & 1.45 \\
%  & 0.20 & 16.3 & 1.49 \\
%  & 0.30 & 11.1 & 1.49 \\
%  & 0.40 & 8.7 & 1.49 \\
% \bottomrule
% \end{tabular}
% \end{table}

\section{Controlling error over patience}
\label{app:eop_control}

An adaptive allowance control can control the EOP under \emph{every} configuration, not just the global null.

\begin{theorem}[EOP control]
\label{thm:eop_control}
    Let $(\bs{\gamma}_t)$ be a spending allowance and, for each stream $k \in [K]$ and start index $i \in \mathbb{N}$, let $\left(M^{(i)}_{tk}\right)_{t \geq i-1}$ be a delayed TSM as in \Cref{thm:globally_valid_detectors}.
    Let $R_{tk}^\gamma := \sum_{i=1}^{t} \gamma_{ik} M^{(i)}_{tk}$ with $R_{0k}^\gamma := 0$, and declare the monitoring rule $\varphi_{tk} := \mathbf{1}\{R^\gamma_{tk} > 1/\alpha\}$.
    For any $\mathcal{F}$-stopping time $\tau \in \mathbb{N}$, let $G^{\mathcal{N}}_\tau := \sum_{k=1}^K \sum_{s=1}^{\tau \wedge (\nu_k - 1)} \gamma_{sk}$ be the total allowance spent on streams while they are still null.
    Then we have
    $$\mathbb{E}_{P, \bs{\nu}, Q} \!\left[ \sum_{k=1}^K \varphi_{\tau k}\, \mathbf{1}\{\nu_k > \tau\}\right] \;\le\; \alpha\, \mathbb{E}_{P, \bs{\nu}, Q}\!\left[G^{\mathcal{N}}_\tau\right] \;\le\; \alpha\, \mathbb{E}_{P, \bs{\nu}, Q}[\tau] ~~\mbox{for all}~~ \bs{\nu} \in \mathbb{N}, P \in \mathcal{P}, Q \in \mathcal{Q}.$$
    In particular, $\mathrm{EOP}(\bs{\varphi}) \le \alpha$.
\end{theorem}

\begin{proof}
    Fix $\bs{\nu}$ and an $\mathcal{F}$-stopping time $\tau$, abbreviate $\mathbb{E}$ for $\mathbb{E}_{P,\bs{\nu}, Q}$, and write $\sigma_k := \tau \wedge (\nu_k - 1)$, which is an $\mathcal{F}$-stopping time and is almost surely finite.
    Since the monitoring rule declares $\varphi_{tk} = \mathbf{1}\{R^\gamma_{tk} > 1/\alpha\}$ and $\mathbf{1}\{x > 1/\alpha\} \le \alpha x$ for $x \ge 0$,
$$\sum_{k=1}^K \mathbb{E}\!\left[\varphi_{\tau k} \mathbf{1}\{\nu_k > \tau\}\right] \le \alpha \sum_{k=1}^K \mathbb{E}\!\left[R^\gamma_{\tau k} \mathbf{1}\{\nu_k > \tau\}\right].$$
On $\{\nu_k > \tau\}$ we have $\tau = \sigma_k$, so $R^\gamma_{\tau k} \mathbf{1}\{\nu_k > \tau\} = R^\gamma_{\sigma_k k} \mathbf{1}\{\nu_k > \tau\} \le R^\gamma_{\sigma_k k}$ pathwise; hence $\mathbb{E}[R^\gamma_{\tau k} \mathbf{1}\{\nu_k > \tau\}] \le \mathbb{E}[R^\gamma_{\sigma_k k}]$.

Up to time $\nu_k - 1$ the conditional law of $X_{tk}$ given $\mathcal{F}_{t-1}$ is still governed by $P$, even if other streams have already changed, so each $\left(M^{(i)}_{tk}\right)_{t \leq \nu_k -1}$ remains a non-negative supermartingale under $\mathbb{P}_{P, \bs{\nu}, Q}$ with respect to the global filtration.
Equation \eqref{eq:spending-bound} then makes $R^\gamma_{tk} - \sum_{s \le t} \gamma_{sk}$ a supermartingale started at $0$ for $t \le \nu_k - 1$, with $\mathbb{E}\left[R^\gamma_{tk}\right] \leq \sum_{s \le t} \gamma_{sk} \leq t < \infty$.
For each $n \in \mathbb{N}$, optional stopping at $\sigma_k \wedge n$ gives
$$\mathbb{E}\!\left[R^\gamma_{\sigma_k \wedge n, k}\right] \le \mathbb{E}\!\left[\textstyle\sum_{s=1}^{\sigma_k \wedge n} \gamma_{sk}\right].$$
Let $n \rightarrow \infty$: on the left, $R^\gamma_{\sigma_k \wedge n, k} \rightarrow R^\gamma_{\sigma_k k}$ almost surely and the terms are non-negative, so Fatou's lemma applies; on the right the partial sums increase, so monotone convergence applies.
Thus, we can interchange limits with expectations, yielding $\mathbb{E}\left[R^\gamma_{\sigma_k k}\right] \le \mathbb{E}\left[\sum_{s=1}^{\sigma_k} \gamma_{sk}\right]$.

Summing over $k$ produces the first inequality in the theorem statement:
$$\sum_{k=1}^K \mathbb{E} \!\left[\varphi_{\tau k}\, \mathbf{1}\{\nu_k > \tau\}\right] \;\le\; \alpha\ \sum_{k=1}^K \mathbb{E}\!\left[\textstyle\sum_{s=1}^{\tau \wedge (\nu_k - 1)} \gamma_{sk}\right] = \alpha\, \mathbb{E}\!\left[G^{\mathcal{N}}_\tau\right].
$$
For the second, $G^{\mathcal{N}}_\tau \le \sum_k \sum_{s \le \tau} \gamma_{sk} = \sum_{s \le \tau} 1 = \tau$, since the allowance satisfies $\sum_k \gamma_{sk} = 1$ at each $s$.
This holds for all $\bs{\nu}$ and $\tau$, and taking suprema gives $\mathrm{EOP}(\bs{\varphi}) \le \alpha$. \qed
\end{proof}

\section{Glossary}
\label{app:glossary}

\begin{longtable}{@{}l p{0.74\textwidth}@{}}
% \caption{Symbols used throughout the paper.}\label{tab:glossary}\\
\toprule
Symbol & Meaning \\
\midrule
\endfirsthead
\toprule
Symbol & Meaning \\
\midrule
\endhead
\midrule
\multicolumn{2}{r}{\emph{continued on next page}} \\
\endfoot
\bottomrule
\endlastfoot

\multicolumn{2}{@{}l}{\textbf{Data and change-point model}} \\[2pt]
$K$ & Number of data streams (nodes). \\
$[K]$ & The stream index set $\{1, \ldots, K\}$. \\
$t$ & Time index, $t \in \mathbb{N}$. \\
$\bs{X}_t$ & Vector of observations at time $t$; $X_{tk}$ is the observation in stream $k$. \\
$\mathcal{P}, \mathcal{Q}$ & Pre- and post-change models: sets of joint distributions for $(\bs{X}_t)$. \\
$P, Q$ & The true pre- and post-change distributions, $P \in \mathcal{P}$, $Q \in \mathcal{Q}$. \\
$\mathcal{P}_k, \mathcal{Q}_k$ & Marginal pre- and post-change models for stream $k$; $P_k, Q_k$ the true marginals. \\
$\nu_k$ & Change-point of stream $k$: the last time governed by $P_k$. \\
$\bs{\nu}$ & Configuration $[\nu_1, \ldots, \nu_K]$, the vector of change-points. \\
$\nu_0$ & First change-point, $\nu_0 := \min_k \nu_k$. \\
$\mathcal{N}(\bs{\nu})$ & Set of null streams, $\{k \in [K] : \nu_k = \infty\}$. \\
$(P, \bs{\nu}, Q)$ & A complete change-point model, specifying the law of $(\bs{X}_t)$. \\
$\mathbb{P}_{P, \bs{\nu}, Q}$, $\mathbb{E}_{P, \bs{\nu}, Q}$ & Probability and expectation under the change-point model $(P, \bs{\nu}, Q)$. \\
$\mathbb{P}_{P, \infty}$, $\mathbb{E}_{P, \infty}$ & Shorthand for the same under the global null $\bs{\nu} = [\infty, \ldots, \infty]$. \\
$\mathcal{F} = (\mathcal{F}_t)$ & Global filtration, $\mathcal{F}_t := \sigma(\bs{X}_1, \ldots, \bs{X}_t)$. \\
$\mathcal{F}_{tk}$ & Marginal filtration generated by stream $k$ alone, $\sigma(X_{1k}, \ldots, X_{tk})$. \\
\addlinespace
\multicolumn{2}{@{}l}{\textbf{Detectors and error criteria}} \\[2pt]
$D$ & Joint detector: a single stopping time targeting $\nu_0$. \\
$\detector$, $\detectork$ & Localized detector $[D_1, \ldots, D_K]$; $\detectork$ targets $\nu_k$. \\
$\alpha$ & User-specified level, $\alpha \in (0,1)$; detectors threshold at $1/\alpha$. \\
$\mathrm{ARL}(\detector)$ & Average run length, $\sup_{P} \mathbb{E}_{P, \infty}[\min_k \detectork]$. ARL-valid if $\geq 1/\alpha$. \\
$\mathrm{PFA}(\detector)$ & Probability of false alarm, $\sup_{P} \mathbb{P}_{P, \infty}(\min_k \detectork < \infty)$. PFA-valid if $\leq \alpha$. \\
$\mathrm{CAD}(\detector; \bs{\nu})$ & Total conditional average delay.\\
$\bs{\varphi}_t$, $\varphi_{tk}$ & Monitoring rule; unlike a detector, may be revised. \\
$\mathrm{EOP}(\bs{\varphi})$ & Per-family error over patience.\\
$\tau$ & An arbitrary $\mathcal{F}$-stopping time at which a monitoring rule is stopped. \\
$G^{\mathcal{N}}_\tau$ & Total allowance spent on streams while they are still null, $\sum_k \sum_{s \leq \tau \wedge (\nu_k - 1)} \gamma_{sk}$. \\
\addlinespace
\multicolumn{2}{@{}l}{\textbf{Supermartingales and the Shiryaev--Roberts procedure}} \\[2pt]
$(M_t)$ & A non-negative supermartingale (NNSM), or a test supermartingale (TSM) for $\mathcal{P}$ when $M_0 = 1$. \\
$i$ & Start index of a delayed TSM. \\
$\Lambda^{(i)}_t$, $\Lambda^{(i)}_{tk}$ & Increment at time $t$ of the TSM seeded at $i$, satisfying $\mathbb{E}_P[\Lambda^{(i)}_t \mid \mathcal{F}_{t-1}] \leq 1$. Superscript dropped when all start indices share increments. \\
$M^{(i)}_t$, $M^{(i)}_{tk}$ & Delayed TSM started at time $i$, $\prod_{j=i}^{t} \Lambda^{(i)}_j$; equals 1 before time $i$. \\
$R_t$ & Shiryaev--Roberts statistic, $\sum_{i \leq t} M^{(i)}_t$; equals $\Lambda_t(R_{t-1} + 1)$ under common increments. \\
$L_t$ & Cumulative likelihood ratio, a TSM under a simple pre-change model. \\
$r_k$ & Almost-sure post-change log-growth rate of the TSM seeded at $\nu_k + 1$ (\Cref{prop:efficiency-gap}). \\
\addlinespace
\multicolumn{2}{@{}l}{\textbf{Spending processes}} \\[2pt]
$\bs{\gamma}_t$, $\gamma_{tk}$ & Spending allowance: predictable, with $\sum_k \gamma_{tk} = 1$ at every $t$ (a budget of one unit per timestep). \\
$\bs{\pi}_t$, $\pi_{tk}$ & Joint spending schedule: predictable, with $\sum_t \sum_k \pi_{tk} = 1$. \\
$R^\gamma_{tk}$, $R^\pi_{tk}$ & Spending statistics $\sum_{i \leq t} \gamma_{ik} M^{(i)}_{tk}$ and $\sum_{i \leq t} \pi_{ik} M^{(i)}_{tk}$. \\
$\detectork^\gamma$, $\detectork^\pi$ & Detectors $\inf\{t : R^\gamma_{tk} > 1/\alpha\}$ and $\inf\{t : R^\pi_{tk} > 1/\alpha\}$. \\
$B_t$ & Cumulative budget spent by time $t$, $\sum_{i \leq t} \sum_k \pi_{ik} \in [0,1]$. \\
\addlinespace
\multicolumn{2}{@{}l}{\textbf{Stream graphs}} \\[2pt]
$G = (\mathcal{V}, \mathcal{E}, \bs{A})$ & Undirected, edge-weighted graph on the streams. \\
$\mathcal{V}$, $\mathcal{E}$ & Vertex set $\{1, \ldots, K\}$ (identified with the streams) and edge set. \\
$\bs{A} = [a_{k\ell}]$ & Symmetric $K \times K$ weight matrix, $a_{kk} = 0$; $a_{k\ell} > 0$ iff $\{k,\ell\} \in \mathcal{E}$. \\
$G_d$, $G_p$ & Dependency or proximity graph. \\
$\partial(k)$ & Neighborhood of node $k$, $\{\ell : a_{k\ell} > 0\}$. \\
$\mathcal{B}_1, \ldots, \mathcal{B}_M$ & Blocks partitioning $\mathcal{V}$ in a clustered dependency graph. \\
$d_G(k, \ell)$ & Graph distance: smallest sum of inverse edge weights along a path. \\
$k_0$ & Source node at which a change originates. \\
$\mathcal{A}_t$ & Active set at time $t$: streams currently declared changed, $\{k : R^\gamma_{tk} > 1/\alpha\}$. \\
$d_G(k, \mathcal{A})$ & Distance from node $k$ to the nearest active node; $d_G(k, \emptyset) := \infty$. \\
$\kappa$ & Proximity kernel: non-increasing $\kappa : [0,\infty] \to [0,\infty)$ with $\kappa(\infty) = 0$. \\
$\xi$ & Bandwidth of the exponential kernel $\kappa(d) = e^{-d/\xi}$. \\
$u_{tk}$ & Attention score, $\kappa(d_G(k, \mathcal{A}_{t-1})) \mathbf{1}\{k \notin \mathcal{A}_{t-1}\}$. \\
$\zeta$ & Focus parameter, $\zeta \in [0,1)$. \\
\addlinespace
\multicolumn{2}{@{}l}{\textbf{Multivariate models}} \\[2pt]
$p$ & Order of the autoregression. \\
$\bs{\mu}$ & Long-run mean $\mathbb{E}[\bs{X}_t] \in \mathbb{R}^K$; $\bs{\mu}_0, \bs{\mu}_1$ its pre- and post-change values. \\
$\bs{\Phi}_j$ & $K \times K$ lag-$j$ coefficient matrix. \\
$\bs{c}$ & Intercept parameter, $(\bs{I} - \sum_j \bs{\Phi}_j)\bs{\mu}$. \\
$\bs{\varepsilon}_t$, $\bs{\Sigma}$ & Gaussian innovations and their covariance. \\
$\bs{\theta}$ & Model parameters $(\bs{\mu}, \bs{\Phi}_1, \ldots, \bs{\Phi}_p, \bs{\Sigma})$; $P_{\bs{\theta}}$ the induced law. \\
$\bs{m}_t(\bs{\theta})$ & Predictable conditional mean $\bs{\mu} + \sum_j \bs{\Phi}_j(\bs{X}_{t-j} - \bs{\mu})$; $\bs{m}^0_t, \bs{m}^1_t$ under $\bs{\theta}_0, \bs{\theta}_1$. \\
$\mathcal{P}_{\bs{\eta}}$ & $K$-cube model: all $P$ with $\bs{X}_t \in [0,1]^K$ and $\mathbb{E}_P[X_{tk} \mid \mathcal{F}_{t-1}] \leq \eta_k$. \\
$\bs{\eta}$, $\eta_k$ & Upper bound on the pre-change conditional mean of each stream. \\
$\lambda^{(i)}_{tk}$ & Predictable bet in $[0, 1/\eta_k]$ used by the TSM seeded at $i$. \\
$\hat{\mu}_{k(t-1)}, \hat{\sigma}_{k(t-1)}$ & Lagged sample mean and standard deviation of stream $k$ used by AGRAPA. \\
$\hat{\mu}^\rho_{kt}, \hat{\sigma}^\rho_{kt}$ & EWMA counterparts with memory parameter $\rho \in [0,1]$; larger $\rho$ forgets faster. \\
$c$ & AGRAPA truncation constant, $c \in (0,1]$, capping bets at $c/\eta_k$. \\
$\lambda^\star$ & Kelly-optimal bet under a known post-change distribution (oracle benchmark). \\
% \addlinespace
% \multicolumn{2}{@{}l}{\textbf{Simulation and application parameters}} \\[2pt]
% $\delta$, $\Delta$ & Magnitude of the post-change mean shift, $\|\bs{\mu}_1 - \bs{\mu}_0\|_2$. \\
% $N$ & Monitoring horizon (number of observations simulated or observed). \\
% $W$ & Window length for windowed AGRAPA bets. \\
\end{longtable}

\end{document}